\documentclass[twocolumn,tighten,times]{aastex702}
\usepackage[T1]{fontenc}
\usepackage{textcomp}
\usepackage{amsmath}
\usepackage{amssymb}
\usepackage[dvipsnames]{xcolor}
\journalinfo{In preparation | Current Version Date: \today}
\graphicspath{{./}{figures/}}
\usepackage{soul}

\begin{document}

\title{\large{Thermodynamic Sensitivity of Coronal Forbidden-Line Magnetometry: \\ DKIST/Cryo-NIRSP Spectropolarimetry and Global MHD Modeling}}

\author[orcid=0000-0003-0103-6569,sname='Dash']{Soumyaranjan Dash}
\affiliation{National Solar Observatory, 22 \'{}\={O}hi\'{}a K\={u} Street, Pukalani, HI 96768, USA}
\email[show]{sdash@nso.edu} 
\correspondingauthor{Soumyaranjan Dash}

\author[0000-0002-7451-9804,sname='Schad']{Thomas A. Schad}
\email[show]{tschad@nso.edu}
\affiliation{National Solar Observatory, 22 \'{}\={O}hi\'{}a K\={u} Street, Pukalani, HI 96768, USA}

\shorttitle{Thermodynamic Sensitivity of Coronal Magnetometry}
\shortauthors{Dash \& Schad}
 
\begin{abstract}
The polarization of optically thin forbidden emission lines encodes magnetic information of the diffuse solar corona through signals jointly shaped by field geometry, plasma thermodynamics, and the line-of-sight distribution of the emitting plasma. We investigate this dependence using off-limb full-Stokes observations of \ion{Fe}{13} 1074.7 $\mathrm{nm}$, alongside spectroscopic \ion{Fe}{13} 1079.8 $\mathrm{nm}$ observations, acquired with DKIST/Cryo-NIRSP on 2024 March 23. We compare these observations with polarized emission synthesized from a steady-state global magnetohydrodynamic simulation developed for the 2024 April 8 total solar eclipse modeling campaign. SDO/AIA differential emission measures and the \ion{Fe}{13} 1074.7/1079.8 nm intensity ratio provide complementary thermal and density constraints. The synthesized emission broadly reproduces the projected coronal morphology, although the model increasingly underestimates emission measure and electron density with height. The baseline synthesis fails to reproduce the distribution of apparent magnetic field polarities inferred from the observed circular polarization. In controlled thermodynamic sensitivity experiments that leave the magnetic field unchanged, rescaling the model density and temperature improves agreement with the observed polarity distribution and linear polarization fraction, while the inferred longitudinal-field amplitude remains underestimated. Thermodynamic changes can thus reverse the inferred polarity by altering the emissivity weighting of opposite-polarity regions along the line of sight. This underscores how DKIST spectropolarimetry alongside independent plasma diagnostics can provide a stringent test of global coronal models.
\vspace{-0.7cm}
\end{abstract}


\section{Introduction}\label{sec:intro}
Magnetic fields govern the dynamics of the outer solar atmosphere and shape the heliosphere, yet coronal magnetic fields remain difficult to infer remotely. Spectropolarimetry of forbidden coronal emission lines offers a means of probing these fields through the Zeeman and saturated Hanle effects \citep{Casini1999ApJ, Judge2007ApJ}; however, their optically thin emission combines contributions from distinct structures along the line of sight (LOS), while the associated weak polarization signals often require long integrations that also average over temporal evolution \citep{Lin2000ApJ}. Consequently, the measured Stokes profiles reflect emissivity-weighted contributions from different plasma and magnetic environments, complicating inference of the underlying coronal magnetic field. Several approaches have been proposed to address this ambiguity, including direct comparisons of polarization synthesized from magnetohydrodynamic (MHD) models with high-sensitivity polarimetric observations \citep[see, \textit{e.g.}][]{Judge2013SoPh,Gibson2016FrASS}.

The 4 m aperture Daniel K. Inouye Solar Telescope \citep[DKIST;][]{Rimmele2020SoPh} and its Cryogenic Near-Infrared Spectropolarimeter (Cryo-NIRSP) provide new capabilities for high-sensitivity coronal magnetometry. Complementing coronal polarimetry from instruments such as the Coronal Multi-channel Polarimeter (CoMP; \citealt{Tomczyk2008SoPh}), Cryo-NIRSP enables measurements of off-limb \ion{Fe}{13} polarization at high spatial and spectral resolution. More than two decades after the pioneering coronal Zeeman measurements of \citet{Lin2000ApJ}, \citet{Schad2024SciA} reported the first DKIST measurements of Zeeman-induced circular polarization in the corona and used polarized forward synthesis from a global coronal model to interpret the spatial structure of the observed signals and the effects of LOS integration.

Global MHD models constrained by photospheric magnetic observations incorporate increasingly sophisticated treatments of coronal physics \citep{Linker1999JGR, Usmanov2018ApJ, vanderHolst2014ApJ, McMurdo2026AA, Wang2025ApJS, Luo2025ApJS} and can reproduce large-scale coronal morphology, including streamer configurations \citep{Mikic2018NatAs,Nandy2018ApJ}. Nevertheless, approximations in coronal energetics and heating \citep{Schmit2009JGRA}, together with limited transition-region resolution \citep{Bradshaw2013ApJ}, can produce discrepancies in density and temperature even where the projected morphology is broadly reproduced. Polarized forward synthesis translates these magnetic and thermodynamic structures into Stokes profiles \citep{Judge2001ASPC, Gibson2016FrASS, pycelp2021ascl, Supriya2025ApJ}, allowing model predictions to be tested against observed coronal polarization \citep{Liu2008ApJ,Dash2020ApJ,Wraback2026ApJ}.

Here we expand upon the model–observation methodology of \citet{Schad2024SciA} through a joint comparison of observed and synthesized intensity, linear polarization, and apparent longitudinal magnetic field, supported by independent thermal and density diagnostics. By varying model density and temperature at fixed magnetic field, we assess how thermodynamic changes affect agreement between observed and synthesized signals. We show that these variations can substantially alter the apparent longitudinal-field signal by changing the relative emissivity contributions of magnetic structures along the LOS. Sections~\ref{sec:2} and \ref{sec:3} describe the observations, data processing, global MHD model, forward synthesis, and thermodynamic experiments. Section~\ref{sec:4} evaluates thermal and density structure using SDO/AIA differential emission measures and the \ion{Fe}{13} density diagnostic. Sections~\ref{sec:5} and \ref{sec:6} present the polarization comparison and summarize its implications.

\begin{figure*}[!htpb]
    \centering
    \includegraphics[width=0.95\linewidth]{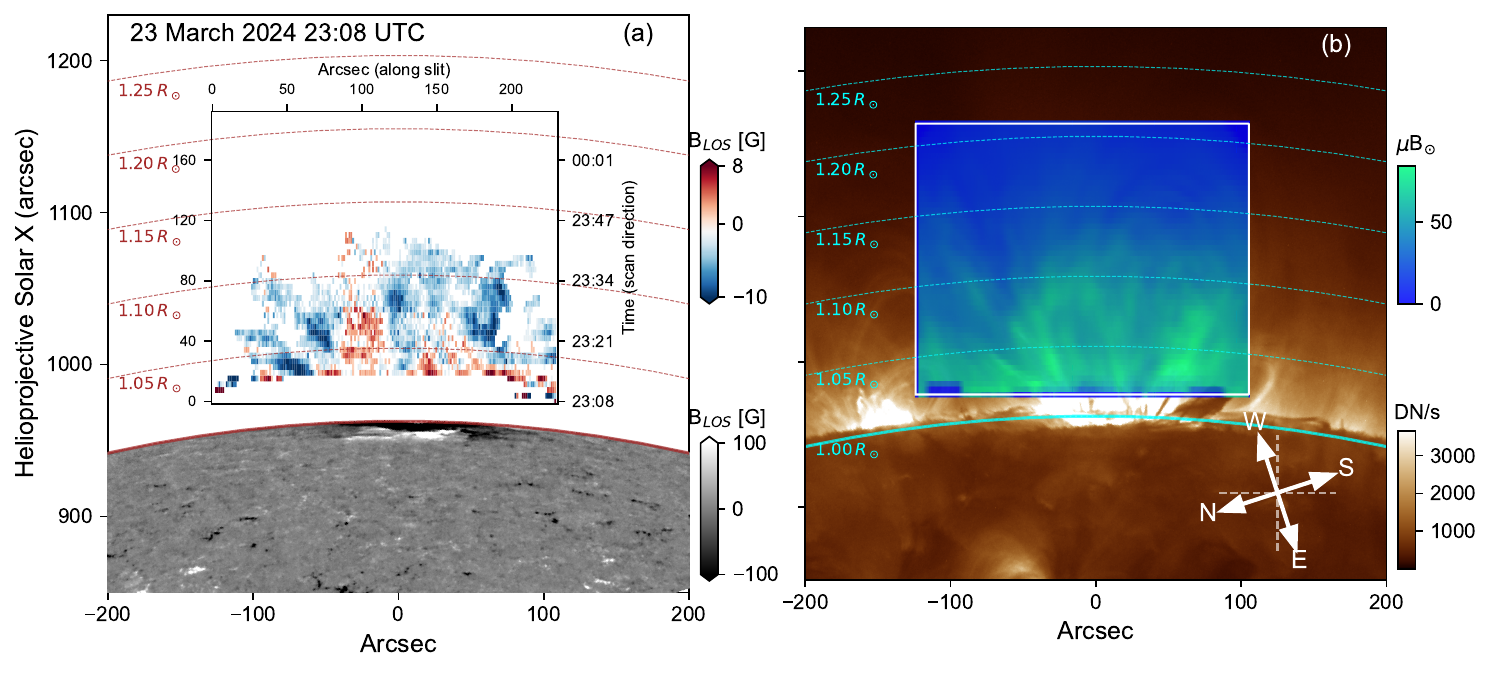}
    \caption{Large-scale context for the DKIST/Cryo-NIRSP off-limb observations beginning on 2024 March 23 at 23:08 UT. (a) SDO/HMI line-of-sight magnetogram rotated to the observing window centered at $\phi=-108^{\circ}$, with the apparent longitudinal magnetic field inferred from Cryo-NIRSP Stokes~$V$ in the inset. (b) SDO/AIA $19.3\,\text{nm}$ image with the \ion{Fe}{13} $1074.7\,\text{nm}$ line-peak intensity inset. Both insets show position along the slit horizontally and raster position (observation time) vertically. Dashed arcs mark projected heliocentric distances of 1.00--1.25~$R_{\odot}$.}
    \label{fig:context}
\end{figure*}

\section{DKIST/Cryo-NIRSP Observations} \label{sec:2}

\subsection{Dataset Overview and Observing Geometry} \label{sec:21}

We obtained high-sensitivity coronal polarimetric observations with Cryo-NIRSP \citep{Fehlmann2023SoPh}, which combines a grating-based slit spectrograph with a context imager. An active region was targeted near the southwest limb, $\left < X,Y \right > = \left < 1036\arcsec, -337\arcsec\right >; \left< R,\phi \right > = \left < 1.13 R_{\odot},-108^{\circ} \right >$, on 2024 March 23 --- approximately two weeks before the 2024 April 8 total solar eclipse. The datasets, available from the DKIST Data Center\footnote{\url{https://dkist.data.nso.edu/}} under the proposal identifier \texttt{pid\_2\_119}, include spectropolarimetric rasters of \ion{Fe}{13} $1074.7\,\text{nm}$ (\texttt{L1-FOOEW}/\texttt{NMNABO}) and spectroscopic rasters of both \ion{Fe}{13} $1074.7\,\text{nm}$ (\texttt{L1-CQQEM}/\texttt{GIANRP}) and \ion{Fe}{13} $1079.8\,\text{nm}$ (\texttt{L1-JBBZI}/\texttt{VRWRHK}).

The primary dataset (\texttt{L1-FOOEW}/\texttt{NMNABO}) targets the $1074.7\,\text{nm}$ line over a field of view of roughly $230\arcsec \times 190\arcsec$, between 23:08 and 00:12 UT on 2024 March 23--24. The slit was oriented perpendicular to the local radial direction and rastered radially outward in $3.73\arcsec$ steps, with $0.12\arcsec\,\mathrm{pixel}^{-1}$ sampling along the slit and a slit width of $0.5\arcsec$. The complete map took just over an hour, dwelling about $58\,\text{s}$ at each step to build signal-to-noise in the faint off-limb corona. Comparison of apparent coronal loop positions in the observed \ion{Fe}{13} intensity map and contemporaneous 19.3 nm images from the Atmospheric Imaging Assembly (AIA; \citealt{Lemen2012SoPh}) aboard the Solar Dynamics Observatory (SDO; \citealt{Pesnell2012SoPh}) yielded a coordinate correction of $(\Delta X,\Delta Y)=(-15\arcsec,+15\arcsec)$, which was applied to the Cryo-NIRSP data.

Figure~\ref{fig:context} shows the Cryo-NIRSP off-limb measurements together with a contemporaneous SDO/Helioseismic and Magnetic Imager (HMI) magnetogram \citep{Scherrer2012SoPh} and SDO/AIA $19.3\,\text{nm}$ data. The inset maps display the Cryo-NIRSP apparent longitudinal magnetic field, inferred from the spectral fitting described below, and the \ion{Fe}{13} intensity within the raster, while the larger-scale observations show the surrounding photospheric magnetic and coronal environment.

\subsection{Spectral Line Fitting} \label{sec:22}

The Cryo-NIRSP calibration pipeline includes up-the-ramp detector processing, dark and flat corrections, polarimetric demodulation, radiometric calibration, and coordinate mapping. Following \citet{Schad2022ApJ,Schad2024SciA}, we assume that the pipeline removes most polarimetric crosstalk, leaving residual effects to be corrected during subsequent fitting of the Level 1 spectra. Our forward model accounts for crosstalk from intensity (\(I\)) to linear (\(Q,U\)) and circular (\(V\)) polarization, linear-to-circular ($Q, U \rightarrow V$) crosstalk, and polarized parasitic photospheric scattered light, while neglecting $V\rightarrow Q,U$ crosstalk. To constrain the \(I\rightarrow Q,U,V\) terms, the background photospheric scattered-light spectrum is modeled using a solar atlas profile, assuming negligible intrinsic linear polarization while allowing an empirical antisymmetric Stokes $V$ component proportional to the wavelength derivative of the intensity profile. This background originates from solar-disk light scattered into the off-limb field by atmospheric and instrumental effects. \(Q,U\rightarrow V\) crosstalk is minimized by imposing antisymmetry on the fitted coronal Stokes \(V\) profile, consistent with the adopted single-Gaussian weak-field model. Each spectrum is fitted with a single-Gaussian coronal forbidden-line component, continuum and photospheric scattered-light contributions, and residual crosstalk terms. The apparent longitudinal coronal magnetic field ($B_\parallel$) is included as a free parameter through the weak-field approximation (WFA).

\begin{figure*}[!htpb]
    \centering
    \includegraphics[width=\linewidth]{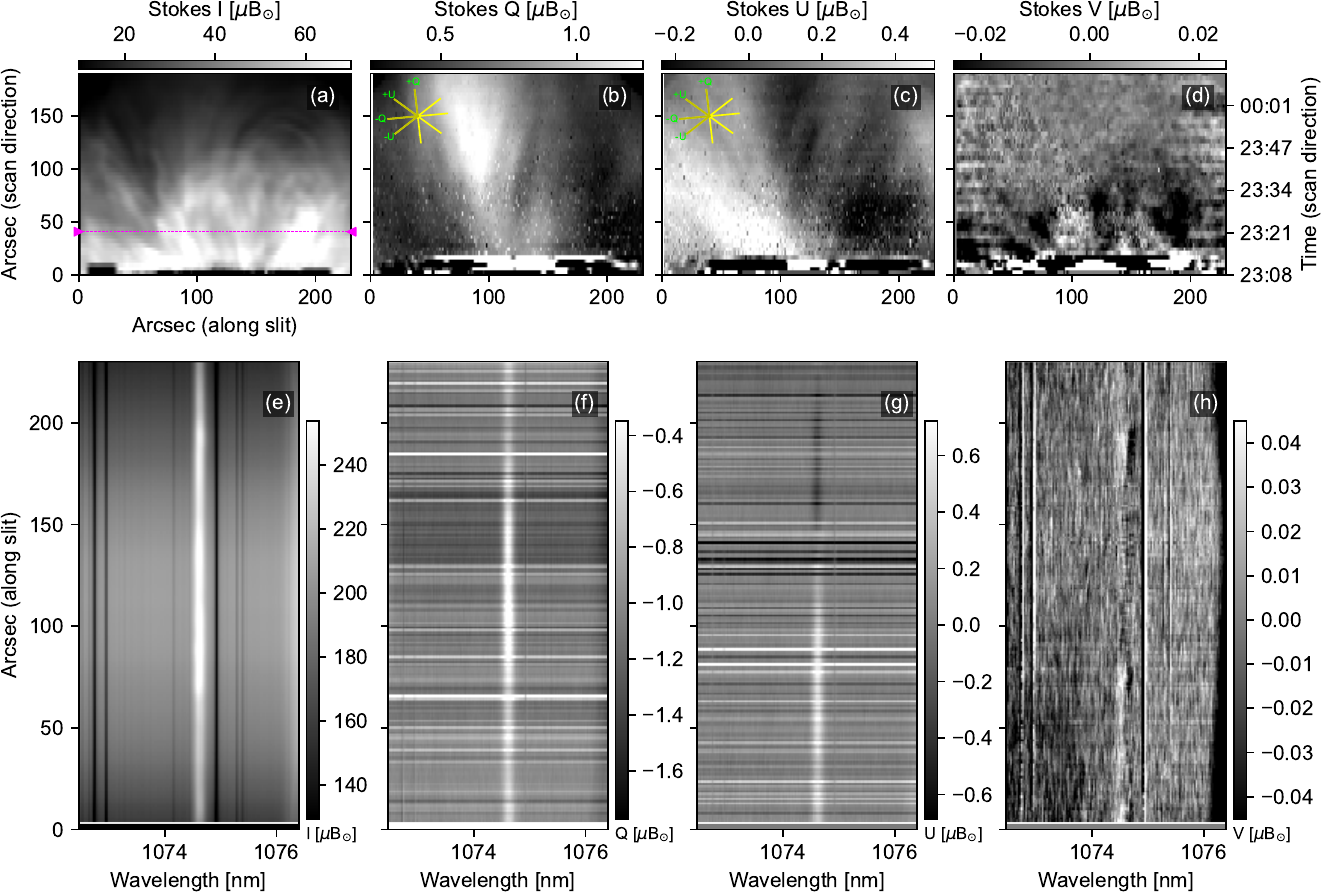}
    \caption{Calibrated Cryo-NIRSP off-limb spectropolarimetry of \ion{Fe}{13} $1074.7\,\text{nm}$. Top: Maps of fitted (a) Stokes~$I$ line-peak amplitude, (b) signed Stokes~$Q$ peak amplitude, (c) signed Stokes~$U$ peak amplitude, and (d) red-wing Stokes~$V$ peak amplitude. Bottom: (e)--(h) Crosstalk-corrected full-Stokes spectra along the slit marked in magenta in (a). Radiances are expressed in units of $\mu B_{\odot}$, where $B_{\odot}$ is the disk-center continuum spectral radiance. The Stokes~$+Q$ reference direction is aligned with the local solar radial direction, as indicated by the yellow crosshairs in (b) and (c). The secondary vertical axis in (d) indicates raster observation times.}
    \label{fig:cryonirsp}
\end{figure*}

Figure~\ref{fig:cryonirsp} shows the Cryo-NIRSP spectropolarimetric data after applying the residual crosstalk corrections described above, isolating the spatial distribution and spectral characteristics of the four Stokes components across the \ion{Fe}{13} $1074.7\,\text{nm}$ line profile. Panels (a)--(d) map the line-peak intensity amplitude alongside the linear ($Q, U$) and circular ($V$) polarization signatures across the entire Cryo-NIRSP field of view. We rotate the polarization reference frame to align Stokes~$+Q$ with the local solar radial direction. The displayed Stokes $V$ amplitude is measured from the red-wing lobe of the emission line so that its sign matches that of the inferred longitudinal magnetic field. Panels (e)--(h) show the Stokes spectra along the slit denoted by the magenta line in panel (a). The spectra show coronal polarization signals alongside Zeeman-like signatures in the photospheric lines of the scattered-light background, likely arising from strong-field regions on the solar disk near the observed limb.

\section{Coronal Modeling and Forward Synthesis Framework} \label{sec:3}

\subsection{Global MHD Model Description} \label{sec:31}

We use simulation products from the Magnetohydrodynamic Algorithm outside a Sphere (MAS) model developed by Predictive Science Inc. \citep{Lionello2009ApJ}\footnote{\url{https://github.com/predsci/MAS/releases/tag/v0.9.7.0}}. MAS solves the resistive thermodynamic MHD equations in three-dimensional spherical geometry and was used to produce predictive coronal simulations for the 2024 total solar eclipse \citep{Downs2025Sci}. Our analysis uses the time-stationary MHD solution for 2024 March 23 (snapshot \#001970), which is publicly available through the associated Zenodo repository \citep{Downs2025Sci_data}. This solution was obtained by relaxing the MAS model to a steady state with a fixed photospheric radial-field boundary, using a nonuniform spherical grid of $284\times292\times630$ cells in $(r,\theta,\phi)$.

The MAS framework computes the plasma density, temperature, velocity, and magnetic-field vector. It includes radiative losses, thermal conduction along magnetic-field lines, and a wave-turbulence-driven prescription for coronal heating and solar-wind acceleration based on low-frequency Alfvén waves launched in the chromosphere \citep{Lionello2014ApJ, Downs2016ApJ, Mikic2018NatAs}. For the eclipse modeling campaign, the lower magnetic boundary was provided by a full-Sun photospheric radial-field distribution constructed with the High-performance Flux Transport (HipFT) model \citep{Caplan2025ApJS}. HipFT assimilates observed photospheric magnetic fields and models their transport and dispersal across the solar surface. For the 2024 March 23 boundary state, HipFT was driven by 720~s near-real-time HMI line-of-sight magnetograms\footnote{\url{http://jsoc.stanford.edu/ajax/lookdata.html?ds=hmi.m_720s_nrt}}. 

\begin{figure*}[htpb]
    \centering
    \includegraphics[width=\linewidth]{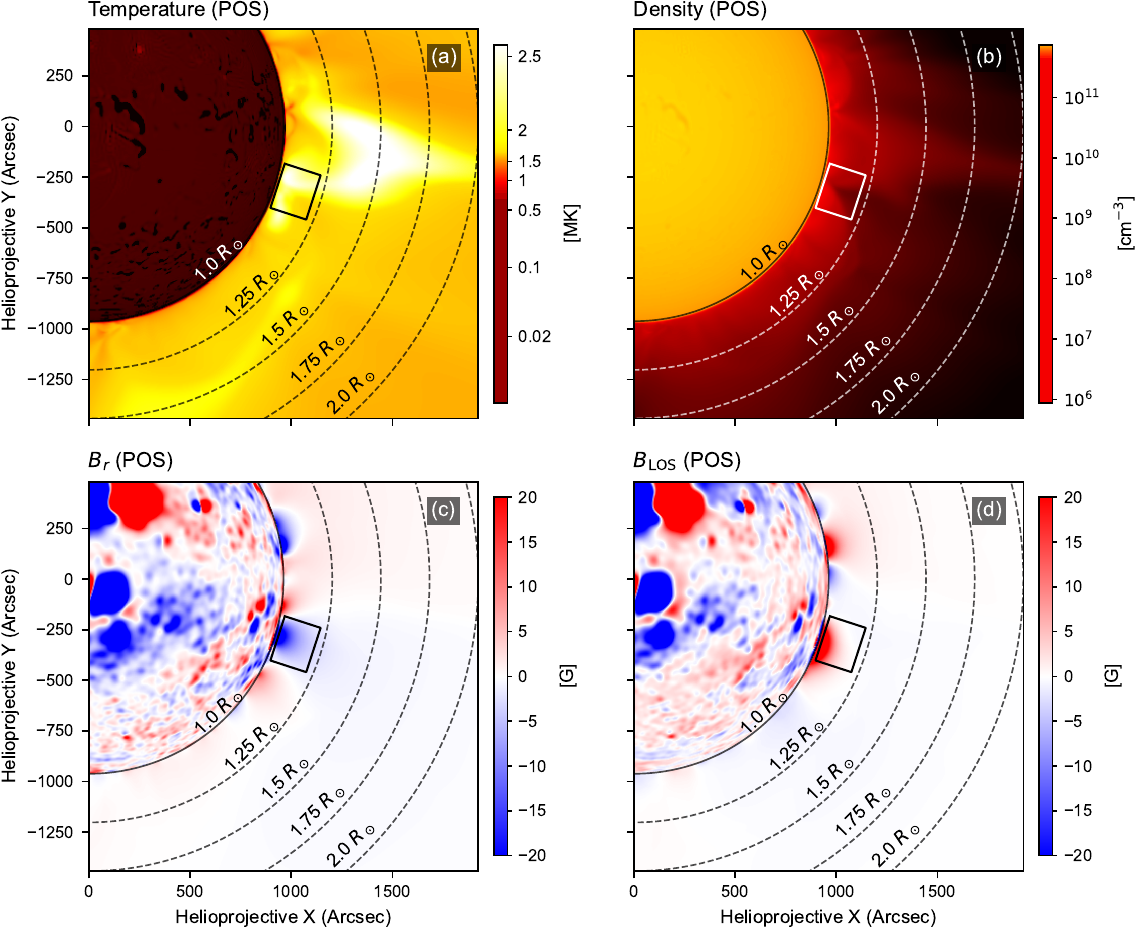}
    \caption{Plane-of-sky representations of the MAS solution, with on-disk values sampled from the model's lower boundary and off-limb values sampled in the plane of the sky through the solar center. Panels show (a) electron temperature, (b) electron density, (c) radial magnetic field $B_r$, and (d) line-of-sight magnetic field $B_{\mathrm{LOS}}$. Dashed arcs mark projected heliocentric distances of $1.0$--$2.0\,R_{\odot}$, and the rectangle outlines the Cryo-NIRSP field of view. Only the subdomain surrounding the DKIST pointing is displayed.}
    \label{fig:mhd}
\end{figure*}

Figure~\ref{fig:mhd} shows the MAS model quantities viewed from Earth on 2024 March 23, with off-limb values sampled in the plane of the sky through the solar center and on-disk values taken from the model's lower boundary. The figure is cropped to the subdomain surrounding the DKIST pointing given by the solid rectangle. Further details of the simulation setup and modeling framework are given by \citet{Downs2025Sci}. Although the eclipse campaign also produced a time-evolving MHD calculation, we use the time-stationary solution here. The time-evolving calculation includes additional boundary energization that can introduce low-altitude thermodynamic structure sensitive to the treatment of flux emergence and numerical resolution. Because the analysis below specifically tests the sensitivity of the \ion{Fe}{13} observables to density and temperature, the stationary solution provides a cleaner reference state for this controlled experiment.

\subsection{Forward Modeling of Coronal Polarization} \label{sec:32}

We forward synthesize the polarization of the coronal \ion{Fe}{13} \(1074.7\,\text{nm}\) forbidden line from the thermodynamic and magnetic state of the MHD solution. For optically thin coronal emission, each Stokes component of the emergent radiation at wavelength \(\lambda\) along the propagation direction \(\vec{\Omega}_0\) is obtained by integrating the corresponding local polarized emission coefficient along the line of sight \citep{Landi1983SoPh,Casini1999ApJ},
\begin{equation}
S_i(\vec{\Omega}_0,\lambda)
=
\int_{\mathrm{LOS}}
\epsilon_i(\lambda,\vec{\Omega}_0,s)\,\mathrm{d}s,
\qquad i\in\{I,Q,U,V\}.\label{eq:rte}
\end{equation}
Here, \(S_i\) denotes the emergent Stokes component and \(\epsilon_i\) the corresponding polarized spectral emission coefficient at position \(s\) along the line of sight. The local emission coefficients depend upon both the thermodynamic and magnetic properties of the emitting plasma. Stokes \(V\) is primarily sensitive to the line-of-sight magnetic-field component through the Zeeman effect, whereas Stokes \(Q\) and \(U\) arise from anisotropic excitation of the emitting ions and are modified by the Hanle effect in the saturated regime, providing sensitivity to the magnetic-field orientation (both relative to the solar surface and the line-of-sight). The underlying atomic level populations and alignment depend on the local plasma conditions and incident radiation field, while collisions can further modify the linear polarization fraction \citep[see, e.g.,][]{Schad2020SoPh}. The changing strength and anisotropy of the photospheric radiation field also introduce an explicit dependence on height above the solar surface.

We calculate the local polarized emission coefficients with the Python package for Coronal Emission Line Polarization \citep[\texttt{pyCELP};][]{pycelp2021ascl}. The package adopts atomic and collisional data from \textsc{CHIANTI} \citep{DelZanna2021} and solves the statistical-equilibrium equations for the level populations and atomic alignment of multilevel ions \citep{Schad2020SoPh}. To limit computational cost, we retain the 50 lowest energy levels in the \ion{Fe}{13} model; the sensitivity of the synthesis to the number of included levels is discussed by \citet{Schad2020SoPh} and \citet{DelZanna2025MNRAS}.

The polarized emission coefficients scale linearly with the adopted iron abundance, which therefore sets the absolute level of the modeled \ion{Fe}{13} emission. We use the CHIANTI coronal abundance set, for which elements with low first ionization potentials are enhanced by \(0.5\)~dex relative to the photospheric abundances of \citet{Asplund2021AA}, giving \(A(\mathrm{Fe})=7.96\) compared with the photospheric value of \(7.46\). Because this abundance factor is common to all Stokes emission coefficients, it scales the absolute polarized radiances but cancels from the linear polarization fraction $L/I$ (with $L=\sqrt{Q^{2}+U^{2}}$), the weak-field estimate of \(B_\parallel\), and the \ion{Fe}{13} \(\lambda1074.7/\lambda1079.8\) density diagnostic of Section~\ref{sec:42}. An abundance mismatch can therefore contribute to discrepancies in absolute intensity, but not to these ratio-based diagnostics, unless the abundances vary along the LOS.

\begin{figure*}[htpb]
    \centering
    \includegraphics[width=\linewidth]{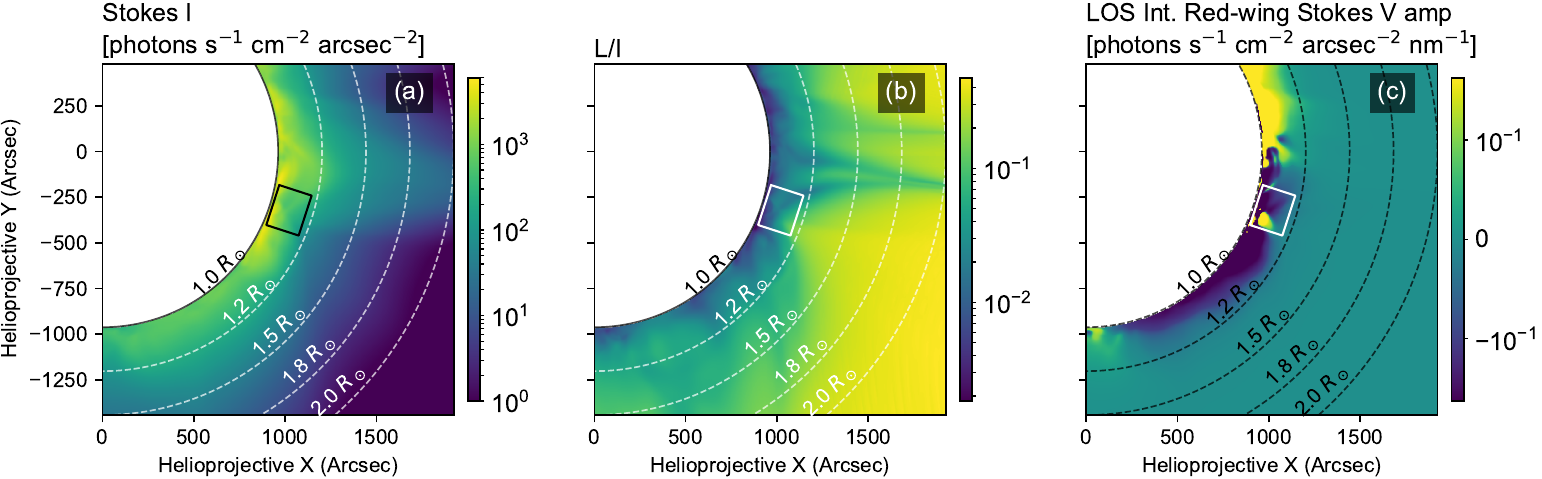}
    \caption{\ion{Fe}{13} $1074.7\,\text{nm}$ observables forward-synthesized with \texttt{pyCELP} using the MAS model solution of Figure~\ref{fig:mhd}, integrated along Earth-directed lines of sight: (a) line-integrated Stokes~$I$, (b) linear polarization fraction $L/I$, (c) Stokes~$V$ amplitude in the red-wing of the line, whose sign corresponds to the inferred longitudinal-field polarity. The rectangle marks the Cryo-NIRSP field of view and dashed arcs indicate projected heliocentric distances. Both $L/I$ and $V$ respond to field geometry and to the emissivity weighting set by $n_{e}$ and $T$.}
    \label{fig:synth_global}
\end{figure*}

The emission coefficients are calculated for the Cryo-NIRSP observing geometry using the solar $B_0$ angle, position angle, and pointing coordinates at the observation time. The MHD grid is transformed to the observer frame so that the LOS direction, plane-of-sky orientation, and projected heights are consistent with the observations. The plane of sky is defined as the plane through the solar center perpendicular to the Sun--Earth LOS. Each ray is traced through the full radial extent of the MHD domain using a radially graded mesh with enhanced resolution near the limb. The local emission profiles are represented by thermally broadened Gaussians, neglecting additional nonthermal broadening and Doppler shifts from LOS plasma velocities. Local variations in terms of velocity perturbations along the LOS can alter the spectral synthesis and are likewise not modeled in the single-Gaussian fits to the observed spectra (Section~\ref{sec:22}), so that both the observed and synthetic $B_\parallel$ correspond to a single effective line profile per pixel. Integrating Equation~\ref{eq:rte} along each ray yields the synthetic Stokes $I$, $Q$, $U$, and $V$ spectra. Figure~\ref{fig:synth_global} shows the resulting observables for the 2024 March 23 MHD solution.

\subsection{Longitudinal-Field Inference}\label{sec:wfa_mas} 

For each synthetic LOS-integrated Stokes spectrum, we infer an effective longitudinal magnetic field $B_\parallel$ using the weak-field approximation (WFA),
\begin{equation}
V(\lambda) = -C\lambda_0^{2}g_{\mathrm{eff}}B_{\parallel}
\frac{\mathrm{d}I}{\mathrm{d}\lambda},
\label{eq:wfa}
\end{equation}
where $C = 4.67\times10^{-12}$~nm$^{-1}$G$^{-1}$, $\lambda_0$ is the rest wavelength, and $g_{\mathrm{eff}}=1.5$ is its effective Land\'e factor. Here $B_\parallel>0$ denotes a field directed toward the observer.  Because LOS velocities are neglected, the local emission profiles share a common line center, yielding symmetric Stokes~$I$ and antisymmetric Stokes~$V$ profiles after LOS integration. If all emitting plasma along a ray shared the same line profile, the ratio $V/(\mathrm{d}I/\mathrm{d}\lambda)$ would be the same at every wavelength. Variations in thermal width along the ray make the pointwise WFA estimates ($B_j$)  wavelength dependent where $j$ indexes the wavelength samples $\lambda_j$ of the synthetic spectrum. Because the synthetic spectra are noiseless and contain only the coronal line, we evaluate $B_j$ directly at each wavelength sample and combine them in an intensity-weighted mean, which weights each sample by the line emission it carries,

\begin{equation}
B_{\parallel} = \frac{\sum_j I_jB_j}{\sum_j I_j},
\qquad
B_j = -\frac{V_j}{C\lambda_0^{2}g_{\mathrm{eff}}
(\mathrm{d}I/\mathrm{d}\lambda)_j},
\label{eq:int_weight}
\end{equation}

where $j$ runs over all 80 wavelength samples $\lambda_j$, spaced by 3~km~s$^{-1}$ over $\pm120$~km~s$^{-1}$ about line center. The resulting $B_\parallel$ represents an effective LOS-integrated field that includes cancellation among oppositely signed magnetic contributions. Atomic alignment is included in the forward synthesis but not explicitly in the WFA conversion.

The observed $B_\parallel$ is obtained from the single-Gaussian full-Stokes fit described in Section~\ref{sec:22}, using the same WFA relation and \(g_{\mathrm{eff}}\). 
A model fit is required for the observations because the measured spectra are noisy and include continuum, scattered-light, and crosstalk contributions. Both estimates combine the pointwise WFA relation over the line profile and differ only in their weighting: the least-squares fit weights each wavelength sample approximately by $(\mathrm{d}I/\mathrm{d}\lambda)^2$, emphasizing the line wings, whereas Equation~(\ref{eq:int_weight}) emphasizes the line core. For a single line profile along the LOS the two return the same $B_\parallel$. They differ only through the wavelength dependence of $B_j$, which can change the inferred sign only where oppositely signed contributions nearly cancel and $|B_\parallel|$ is small.

\subsection{Controlled Thermodynamic Scaling Experiments} \label{sec:34}

In addition to the forward synthesis of the unmodified MAS solution (hereafter the baseline synthesis), we perform controlled thermodynamic rescaling experiments in which density and temperature are varied while the magnetic field and geometry are held fixed. These experiments are designed to determine how changes in the plasma state redistribute the emissivity along the line of sight and modify the resulting observables. Exploring this dependence is physically motivated by uncertainties in the coronal heating prescriptions of global MHD models and by limited transition-region resolution \citep{Bradshaw2013ApJ}, both of which can affect the resulting coronal density and temperature.

We implement these experiments by rescaling the model electron density and temperature by constant multiplicative factors, \begin{equation}\label{eq:scaling}
n_{e} \rightarrow f_{\rho}\,n_{e}, \qquad T \rightarrow f_{T}\,T,
\end{equation}
applied uniformly throughout the domain, while the magnetic field vector, model geometry, and observing LOS are left unchanged. These rescaled states are not intended to represent self-consistent MHD equilibria or corrected coronal solutions; instead, they provide a controlled means of altering the distribution of the \ion{Fe}{13} emission coefficients within an otherwise unchanged magnetic configuration. For each rescaled model, we recompute the ionization equilibrium fractions and solve the statistical-equilibrium equations at the modified $(n_e,T)$ before recalculating the local polarized emission coefficients. The rescaling therefore does not simply multiply the baseline emissivities: the \ion{Fe}{13} ion fraction, level populations, atomic alignment, and collisional rates all respond to the altered plasma state.

We explore this parameter space with 19 separate forward-synthesis calculations: the unperturbed baseline; six density-only runs with $f_{\rho} = 0.5$, $0.6$, $0.8$, $1.2$, $1.4$ and $1.5$ at $f_{T} = 1$; six temperature-only runs with the same factors applied to \(f_T\) at $f_{\rho} = 1$; and six combined runs at $f_{T} = 0.6$ with $f_{\rho} = 1.5$, $2$, $3$, $6$, $11$ and $16$, which extend the density search to order-of-magnitude enhancements. Each calculation performs the full polarized forward synthesis for the specified thermodynamic state.

We assess the resulting syntheses jointly against three observables: the polarity of the inferred longitudinal field $B_{\parallel}$, the linear polarization fraction $L/I$, and the peak line intensity. For the detailed comparisons below, we carry forward the case \(f_\rho=1.5,\ f_T=0.6\), which substantially improves agreement with the observed $B_\parallel$ polarity distribution while bringing aspects of the intensity and linear polarization distributions closer to the observations. This choice is not the result of a formal optimization and is not interpreted as a unique thermodynamic solution; rather, it provides a representative rescaled state for examining how thermodynamic changes affect the polarized observables at fixed magnetic field. The temperature re-scaling modifies the polarity of $B_\parallel$ more substantially as compared to density perturbations alone (Appendix~\ref{app:sweep}). The full parameter sweep is shown in Appendix~\ref{app:sweep}.

\section{Plasma Diagnostics and Thermodynamic Constraints} \label{sec:4}

We constrain the coronal plasma independently of the polarimetry using two complementary diagnostics: a differential emission measure (DEM) inversion of SDO/AIA images, which characterizes the LOS-integrated emission measure as a function of temperature, and the density-sensitive \ion{Fe}{13} $1074.7/1079.8\,\mathrm{nm}$ line-intensity ratio.

\subsection{Differential Emission Measure} \label{sec:41}
The intensity measured in each extreme-ultraviolet (EUV) channel $i$ represents optically thin coronal emission integrated along the LOS. The measured intensity $I_i$ relates to the continuous differential emission measure (DEM), $\mathcal{E}(T) = n_e^2 (ds/dT)$, through the integral:

\begin{equation}
I_i = \int R_i(T)\,\mathcal{E}(T)\,dT,
\label{eq:dem_integral}
\end{equation}

\noindent where $R_i(T)$ is the temperature response function of the channel $i$. For SDO/AIA observations, Equation~(\ref{eq:dem_integral}) can be discretized into a linear system across a finite set of $N_T$ temperature bins:

\begin{equation}
I_i \approx \sum_{j=1}^{N_T} R_i(T_j)\,EM_j,
\label{eq:dem_obs}
\end{equation}

\noindent where $EM_j = \int_{\Delta T_j} \mathcal{E}(T)\,dT$ is the total emission measure within the $j$-th temperature bin. We solve this underdetermined system using the regularized inversion of \citet{Plowman2020ApJ}, which enforces positivity through an exponential parameterization of the DEM and regularizes its logarithmic variation with \(\log T\), where $\log T \equiv \log_{10}(T/\mathrm{K})$. The inversion uses $N_T = 32$ bins of width $\Delta\log T = 0.05$, with centers spanning $\log T = 5.48$--$7.03$. The input consists of six coronal AIA channels (9.4, 13.1, 17.1, 19.3, 21.1, and 33.5 nm) averaged over 23:08--23:38~UT, with empirical uncertainties given by the per-pixel temporal standard deviation of each channel over that interval. We compute the temperature responses $R_i(T)$ for the observation date, including the instrument degradation and normalization to SDO/EVE \citep{Boerner2014SoPh}, with the same ionization equilibrium and coronal abundances (\verb|sun_coronal_2021_chianti|) as the \ion{Fe}{13} synthesis (Section~\ref{sec:32}).

For the model, we compute the emission measure distribution in the same temperature bins directly from the MAS solution. For each bin $j$, we sum over the LOS samples $k$ whose temperatures $T_k$ fall within $\Delta T_j$:
\begin{equation}
EM_{\mathrm{MHD},j}
=
\sum_{k:\,T_k\in\Delta T_j}
n_{e,k}^{2}\,\Delta s_k,
\label{eq:dem_mhd}
\end{equation}
\noindent where $T_k$, $n_{e,k}$, and $\Delta s_k$ are the temperature, electron density, and LOS path length of sample $k$, respectively. We characterize both the observed and modeled distributions by their EM-weighted mean log temperature, $\log T_{\mathrm{eff}} \equiv \langle\log T\rangle_{\mathrm{EM}} = \sum_j EM_j \log T_j \big/ \sum_j EM_j$.

\begin{figure*}[htpb]
    \centering
    \includegraphics[width=\linewidth]{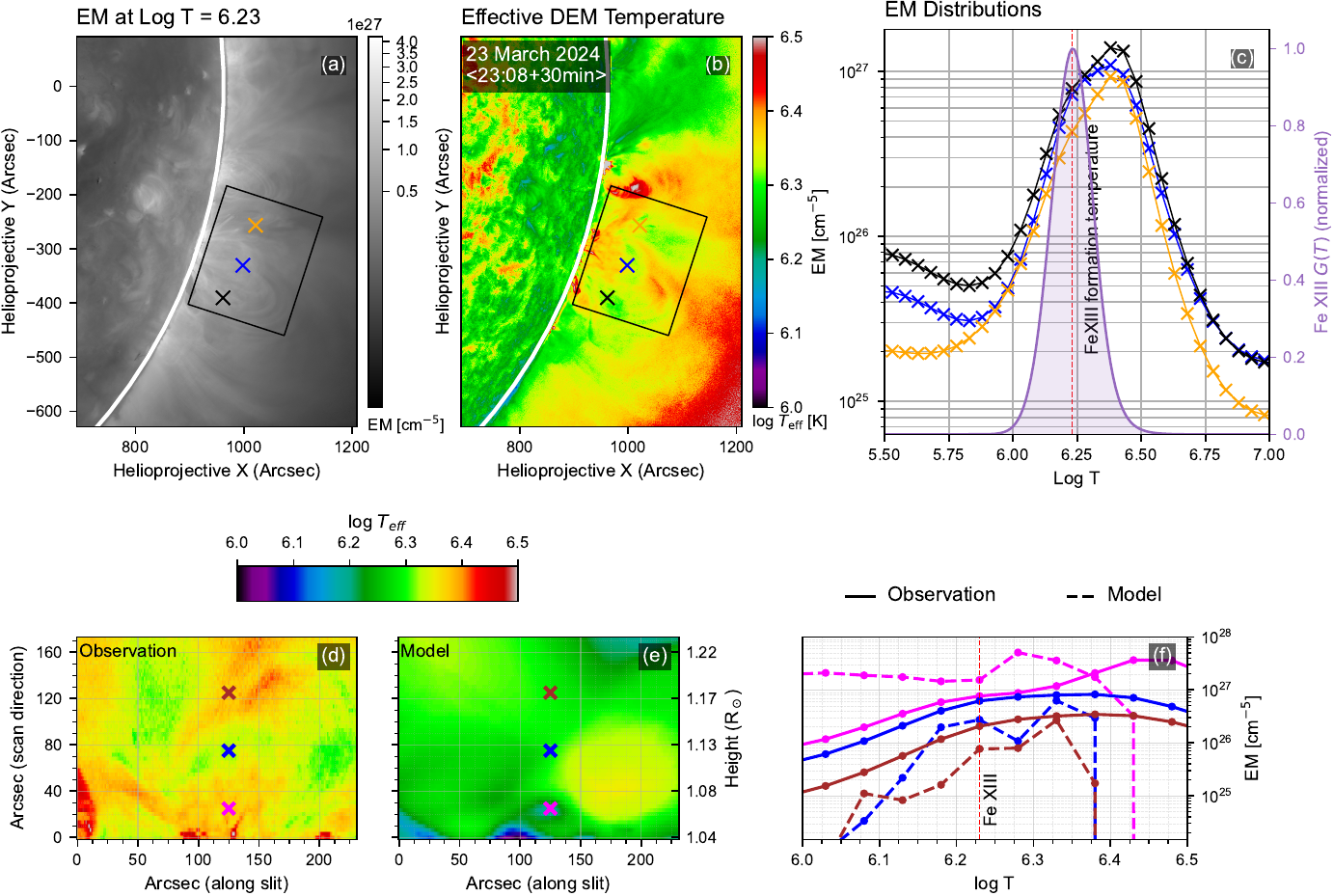}
    \caption{Thermal structure of the corona in and around the Cryo-NIRSP field of view. \textit{Top row: AIA-inferred emission measure.} (a) EM in the $\Delta\log T=0.05$ bin centered at $\log T=6.23$, near the peak of the representative \ion{Fe}{13} 1074.7~nm contribution function. (b) EM-weighted mean log temperature, $\langle\log T\rangle_{\rm EM}$. The white curve marks the limb and the black rectangle outlines the Cryo-NIRSP field of view. (c) EM distributions at the three positions marked by crosses in (a) and (b); the purple curve shows the normalized \ion{Fe}{13} 1074.7~nm contribution function $G(T)$ (right axis). \textit{Bottom row: observation--model comparison.} (d) AIA-inferred $\langle\log T\rangle_{\rm EM}$ resampled onto the Cryo-NIRSP raster. (e) Corresponding quantity computed directly from the MAS solution along the same lines of sight; the right axis gives projected heliocentric distance. (f) Observed (solid) and modeled (dashed) EM distributions at the three marked positions, with color identifying position.}
    \label{fig:dem}
\end{figure*}

Figure~\ref{fig:dem} shows the AIA-inferred emission measure structure surrounding the Cryo-NIRSP field of view (top row) and compares the observed and modeled temperature and emission measure distributions within it (bottom row). The EUV and forbidden-line diagnostics sample different parts of the same thermal distribution. The representative, normalized \ion{Fe}{13} 1074.7~nm contribution function peaks at $\log T = 6.23$ ($1.7$~MK) and falls to half its maximum at $\log T = 6.14$ and $6.32$ (Figure~\ref{fig:dem}c). The inverted AIA emission measure distribution peaks at a higher temperature, near $\log T = 6.4$; hence much of the AIA-inferred emission measure lies above the temperatures at which \ion{Fe}{13} forms.

The modeled emission measure is closest to the AIA-inferred distribution near the limb but falls increasingly below it with projected height (Figure~\ref{fig:dem}f). The deficit is largest above the \ion{Fe}{13} formation range, where the model contains substantially less hot plasma emission measure than inferred from AIA. Consequently, the modeled EM-weighted mean log temperature is lower than the observed value across the field of view (Figure~\ref{fig:dem}d,e).

\subsection{\texorpdfstring{\ion{Fe}{13}}{Fe XIII} Density Diagnostics}
\label{sec:42}

The intensity ratio of the forbidden \ion{Fe}{13} lines at $1074.7\,\text{nm}$ and $1079.8\,\text{nm}$ provides an electron-density ($n_e$) diagnostic \citep{Landi2016JGRA,Schad2023ApJ}. Collisional excitation and photoexcitation by the solar disk jointly determine the populations of the upper levels of the two transitions, causing
the ratio $R = I_{1074.7}/I_{1079.8}$ to depend primarily on $n_e$, with an additional dependence on heliocentric distance through the incident disk radiation. We calculate $R(n_e,h)$ with \verb|pyCELP| at a representative \ion{Fe}{13} formation temperature of \(\log T=6.23\) and tabulate it as a function of density and height $h$. Under the plane-of-sky approximation, we infer the density at each pixel by inverting the ratio curve at its projected height:
\begin{equation}
n_e
=
R_h^{-1}\!\left(
\frac{I_{1074.7}}{I_{1079.8}}
\right).
\label{eq:ratio_obs}
\end{equation}
\noindent For the observations, we use the spectroscopic rasters \texttt{GIANRP} and \texttt{VRWRHK} (Section~\ref{sec:21}), acquired consecutively between 22:38 and 22:51~UT, shortly before the spectropolarimetric raster. With 401 raster steps compared with 51 for the spectropolarimetric raster, these observations provide substantially finer spatial sampling over a slightly smaller field of view. The intensities are the line-integrated intensities from single-Gaussian fits to the two lines. For the model, we synthesize both lines along the same LOS with the forward calculation of Section~\ref{sec:32} and apply the same inversion to their ratio. The resulting densities are therefore effective densities inferred from LOS-integrated \ion{Fe}{13} emission rather than local electron densities.

\begin{figure*}[htpb]
    \centering
    \includegraphics[width=\linewidth]{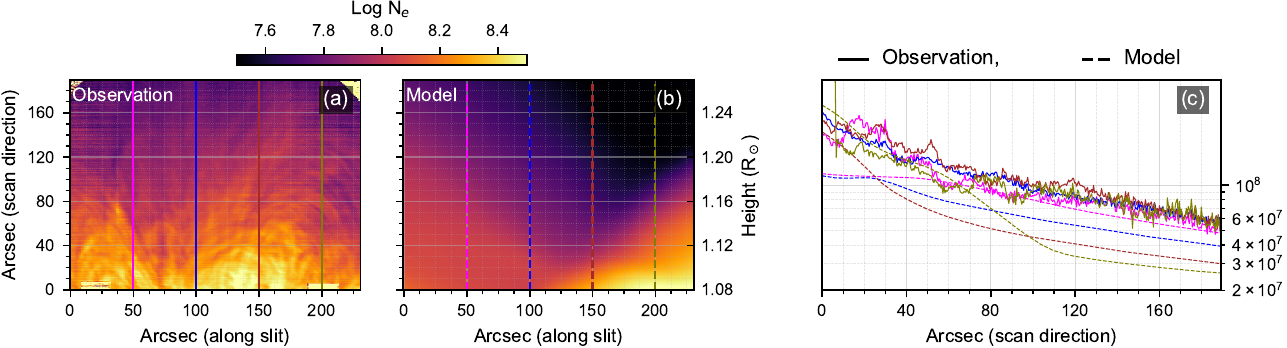}
    \caption{Electron density inferred from the \ion{Fe}{13} 1074.7/1079.8~nm intensity ratio (Equation~\ref{eq:ratio_obs}). (a) Observations from the \texttt{GIANRP} and \texttt{VRWRHK} rasters. (b) Corresponding density inferred from the synthesized line intensities. Panels (a) and (b) share the color scale above them; the right-hand axis of (b) gives projected heliocentric distance. (c) Density profiles along the scan direction at the four slit positions marked in (a) and (b), with observations shown as solid curves and the model as dashed curves; color identifies slit position.}
    \label{fig:density}
\end{figure*}

Figure~\ref{fig:density} compares the observed and modeled inferred-density maps. Near the base of the field of view, the two are comparable. With increasing height, the observed density declines gradually and almost uniformly along the slit, whereas the modeled density declines more steeply (Figure~\ref{fig:density}c). The difference is smallest along the cut at $50\arcsec$ and largest along the cuts at $150\arcsec$ and $200\arcsec$. The observed map also shows fine, loop-like structure that the smoother model map does not capture. The growing density deficit with height broadly mirrors the emission-measure discrepancy of Section~\ref{sec:41}. Both diagnostics integrate emission along the LOS, and because the model need not place the same emitting structures along a given ray as the observed corona, we interpret these differences primarily in terms of their large-scale trends.

\section{Results and Discussion} \label{sec:5}

The independent plasma diagnostics of Section~\ref{sec:4} reveal discrepancies between the observed and modeled thermodynamic structure. We now examine the complementary constraints provided by \ion{Fe}{13} intensity and polarization, comparing the observations with the baseline and representative rescaled syntheses.

\subsection{Observed versus Synthesized \texorpdfstring{\ion{Fe}{13}}{Fe XIII} Signals}
\label{sec:51}

Figure~\ref{fig:obs_vs_model} compares the observed and synthesized \ion{Fe}{13} quantities. The top row shows (a) the observed Cryo-NIRSP 1074.7~nm line-peak spectral radiance, (b) the linear polarization fraction ($L/I$), and (c) the inferred longitudinal magnetic field ($B_{\parallel}$). The middle and bottom rows show the corresponding quantities from the baseline and rescaled ($f_{\rho}=1.5$, $f_T=0.6$; Section~\ref{sec:34}) syntheses, respectively. Figure~\ref{fig:slit_cuts} shows cuts through these maps along three tracks: S1 and S2 run along the slit at fixed projected height, while S3 runs radially outward. These cuts illustrate the spatial variations and differences between the observations and syntheses.

The observed and synthetic quantities are evaluated on the same spatial sampling grid, allowing direct pixel-by-pixel comparison. The observed intensity, $L/I$, and $B_{\parallel}$ are all derived from the full-Stokes profile fits described in Section~\ref{sec:22}. The observed intensity and $L/I$ are shown over the full field of view, whereas the observed  $B_{\parallel}$ map is restricted to pixels with $|B_{\parallel}|/\sigma_B>2$ between 1.05 and 1.14~$R_{\odot}$, where $\sigma_B$ is the formal uncertainty from the profile fit (median 1.3~G). Fits for which $B_{\parallel}$ is unconstrained or reaches a parameter bound are also excluded. The following subsections assess the agreement between observations and syntheses for each of these three quantities.

\subsubsection{\texorpdfstring{\ion{Fe}{13}}{Fe XIII} Line Intensity}\label{sec:511}

The observed and synthesized \ion{Fe}{13} intensity maps exhibit similar large-scale morphology (Figure~\ref{fig:obs_vs_model}a, d, g). All three show a bright, low-lying region, with the dominant emitting structures broadly co-spatial and the intensity generally decreasing with height. At finer spatial scales, however, the observations reveal narrow, loop-like features absent from the smoother syntheses, as further illustrated by the along-slit intensity cuts S1 and S2 (Figure~\ref{fig:slit_cuts}). As in the electron-density comparison of Section~\ref{sec:42}, the limited spatial resolution of the MAS grid near the limb likely contributes to these differences, although discrepancies in the modeled plasma distribution may also play a role.

On the common intensity scale of Figure~\ref{fig:obs_vs_model}(a, d, g), both syntheses are generally fainter than the observations. The thermodynamic rescaling redistributes the emission rather than scaling it uniformly. As illustrated by the radial intensity cut S3 (Figure~\ref{fig:slit_cuts}), it enhances the emission near the limb, where the two syntheses bracket the observations over part of the cut, but reduces the emission farther outward, producing a steeper decline with height. Consequently, the rescaling improves agreement in some regions while increasing the discrepancy elsewhere. Neither synthesis reproduces the observed intensity across the full field of view.

This spatially dependent response reflects the optically thin, LOS-integrated nature of the emission. Although the density and temperature rescaling factors are applied globally, their effects on the local \ion{Fe}{13} emissivity depend on the original plasma conditions. The rescaling therefore alters the relative contributions of emitting structures along each line of sight, which can differ substantially between rays \citep{Judge2013SoPh, Schad2021SoPh, Gibson2016FrASS}.

\subsubsection{Linear Polarization Fraction}\label{sec:512}

The observed $L/I$ ranges from about 0.005 to 0.07, with a median of 0.023, and generally increases with height. Both syntheses reproduce this overall rise (Figure~\ref{fig:obs_vs_model}b, e, h), but differ substantially in magnitude. The baseline synthesis has larger $L/I$ than observed over most of the field of view, with the discrepancy increasing outward along S3 (Figure~\ref{fig:slit_cuts}). In contrast, the rescaled synthesis produces smaller $L/I$ near the limb but approaches the observed values at greater heights.

The observed $L/I$ also exhibits considerable spatial variation at fixed height. Between $1.09$ and $1.14\,R_\odot$, lower $L/I$ values tend to occur in brighter emitting regions, although the correspondence is not uniform across the field of view. Several physical effects may contribute to these patterns. Collisions reduce the atomic alignment induced by anisotropic disk radiation, leading to stronger depolarization at higher densities \citep{Casini1999ApJ,Schad2020SoPh}. Together with the increasing anisotropy of the disk radiation, the declining density can contribute to the general rise of $L/I$ with height. Magnetic-field geometry can also introduce spatial structure, including localized reductions in linear polarization near the Van Vleck inclination, where the local linear polarization vanishes \citep{Charvin1965AnAp,House1977ApJ}. The relative contributions of these effects are difficult to distinguish in the LOS-integrated emission.

\subsubsection{Apparent Longitudinal Magnetic Field}\label{sec:513}

The observed $B_\parallel$ is the least certain of the three observables in terms of amplitude. Its median unsigned amplitude is $2.6$~G against a median formal uncertainty of $1.3$~G, and its significance depends strongly on height. The median $|B_\parallel|/\sigma_B$ exceeds 2 between about $1.05$ and $1.11\,R_\odot$ and falls below 1.5 above $1.14\,R_\odot$, as the line emission and Stokes $V$ weaken. Below $1.05\,R_\odot$, scattered light from the disk dominates. We therefore restrict the $B_\parallel$ comparison to $1.05$--$1.14\,R_\odot$ and pixels above the adopted significance threshold. For the polarity statistics in Table~\ref{tab:sign}, we use the narrower $1.09$--$1.14\,R_\odot$ range, which avoids the region most affected by scattered light.

Within this height range, both syntheses yield substantially smaller inferred field amplitudes than observed. For pixels with $|B_\parallel|>2\sigma_B$, the median unsigned amplitude is approximately $0.5$~G in both syntheses, compared with $3.5$~G in the observations. The polarity agreement, however, differs markedly. The baseline synthesis has the observed polarity in only $48.9\%$ of the selected pixels, compared with $76.1\%$ for the rescaled synthesis (Table~\ref{tab:sign}). Because the magnetic field is unchanged between the two syntheses, this improvement results entirely from the altered thermodynamic state. This improvement does not imply that the rescaled plasma state is more consistent with the AIA-inferred thermal structure. The modeled EM-weighted mean temperature is already lower than the AIA-inferred value (Section~\ref{sec:41}), and the temperature reduction in our adopted case increases this difference. The rescaling is intended to test the sensitivity of the synthesized stokes observables to the plasma contributing within the \ion{Fe}{13} formation range (Section~\ref{sec:53}) along the LOS, rather than to reproduce the observed temperature distribution.

\begin{table}[htbp]
\centering
\caption{Pixel-by-pixel polarity agreement between the observed and synthesized longitudinal magnetic fields, expressed as the percentage of selected pixels ($N$) with matching signs.}
\label{tab:sign}
\footnotesize
\begin{tabular*}{\columnwidth}{@{\extracolsep{\fill}}lrrr@{}}
\hline\hline
$|B_{\parallel}|$ cut & $N$ & Baseline & Rescaled \\
\hline
\multicolumn{4}{@{}l@{}}{    \textit{Projected heliocentric distance: $1.09$--$1.14\,R_{\odot}$}} \\[3pt]
$>2\sigma_B$          & 1253 & 48.9\% & 76.1\% \\
$>3\sigma_B$          & 852  & 46.7\% & 82.3\% \\
$>3\,\mathrm{G}$      & 850  & 42.7\% & 78.2\% \\
$>5\,\mathrm{G}$      & 226  & 31.4\% & 71.7\% \\[6pt]
\multicolumn{4}{@{}l@{}}{     \textit{Projected heliocentric distance: $1.06$--$1.14\,R_{\odot}$}} \\[3pt]
$>3\sigma_B$          & 1729 & 49.2\% & 81.1\% \\
\hline
\end{tabular*}
\par\vspace{6pt}
\noindent\parbox{\columnwidth}{%
    \raggedright\footnotesize
    \textit{Note.} Selections use the observed $|B_{\parallel}|$ and its formal uncertainty $\sigma_B$. The rescaled synthesis adopts $f_{\rho}=1.5$ and $f_T=0.6$ at fixed magnetic field.}
\end{table}

\begin{figure*}[htpb]
    \centering
    \includegraphics[width=\linewidth]{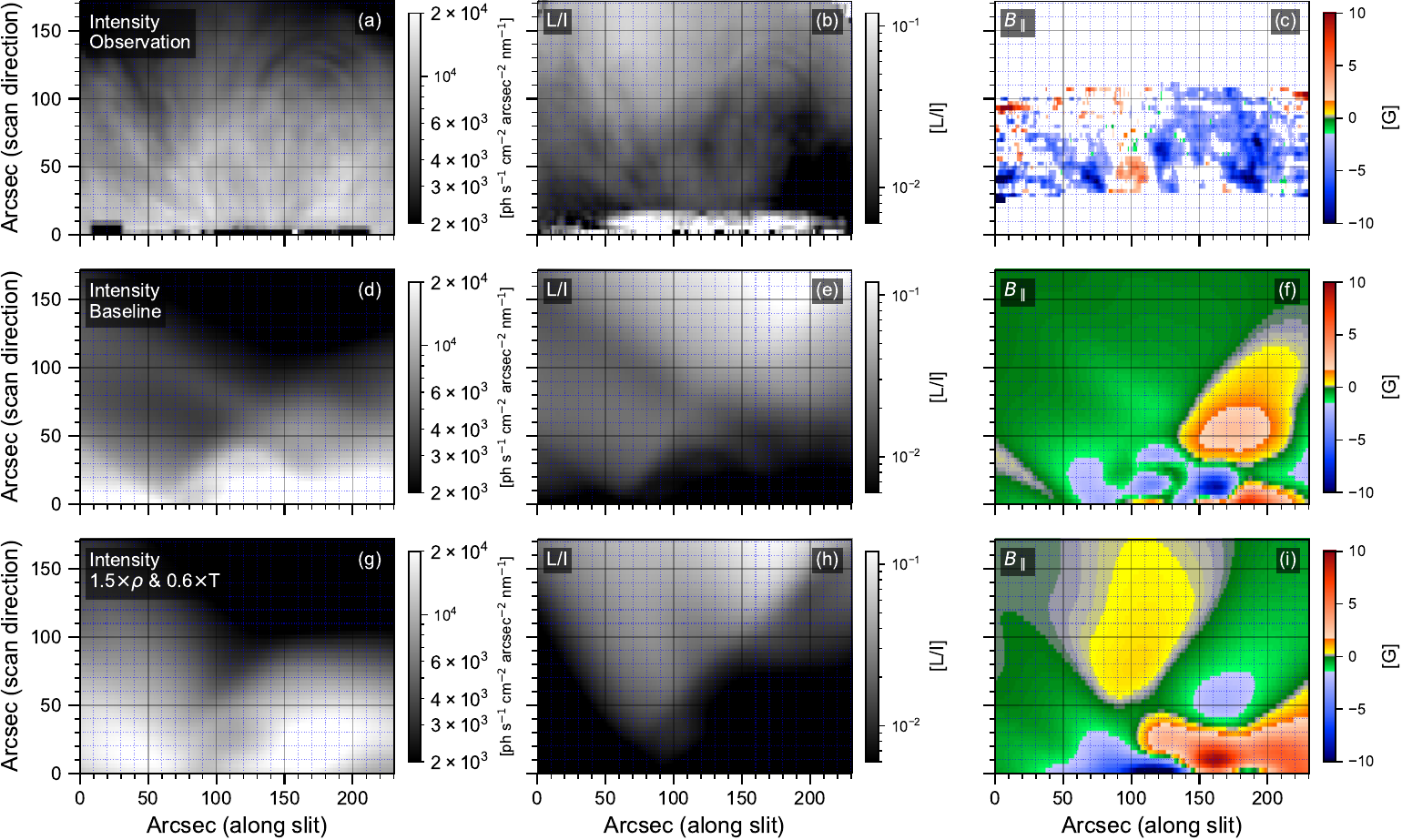}
    \caption{Observed and forward-modeled \ion{Fe}{13} $1074.7\,\text{nm}$ observables within the Cryo-NIRSP field of view. Columns: (left) line-peak spectral radiance, (middle) linear polarization fraction $L/I$, (right) longitudinal field $B_{\parallel}$ recovered under the weak-field approximation. Rows: (a--c) the Cryo-NIRSP observations, (d--f) the baseline MAS synthesis for 2024 March 23, and (g--i) the synthesis after the thermodynamic rescaling $f_{\rho} = 1.5$, $f_{T} = 0.6$ of Equation~(\ref{eq:scaling}). Each column shares one color scale. The horizontal axis runs along the slit and the vertical axis along the raster scan. The observed $B_{\parallel}$ in panel (c) is shown only where $|B_{\parallel}|/\sigma_B>2$ between $1.05$ and $1.14\,R_{\odot}$; the synthetic fields are inferred from the modeled Stokes~$I$ and $V$ profiles using the intensity-weighted WFA estimator described in Section~\ref{sec:wfa_mas}. The magnetic field is identical in the baseline and rescaled syntheses.}
    \label{fig:obs_vs_model}
\end{figure*}

\begin{figure*}[htpb]
    \centering
    \includegraphics[width=\linewidth]{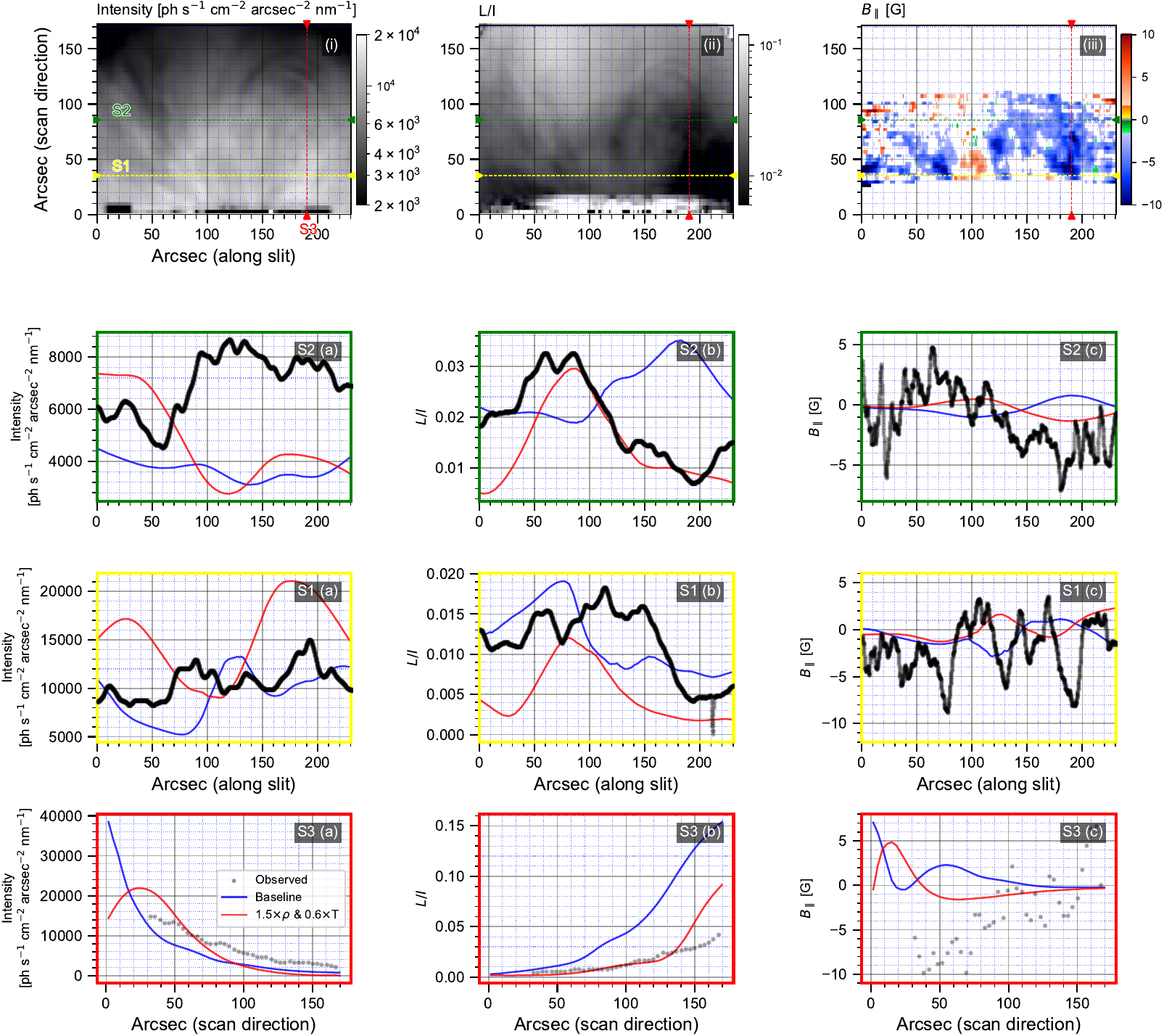}
    \caption{Cuts through the maps of Figure~\ref{fig:obs_vs_model}. Top row: observed (i) intensity, (ii) $L/I$, (iii) $B_{\parallel}$, with the three tracks overlaid --- S1 (yellow) and S2 (green) along the slit at projected heights of $1.06$ and $1.11\,R_{\odot}$, and S3 (red) radially outward along the scan. Lower rows: profiles along S2, S1 and S3 for (a) intensity, (b) $L/I$ and (c) $B_{\parallel}$, comparing observations (black) with the baseline (blue) and rescaled (red) syntheses.}
    \label{fig:slit_cuts}
\end{figure*}

The improvement is also evident in the spatial distribution of polarities (Figure~\ref{fig:obs_vs_model}c, f, i). The baseline synthesis contains an extensive positive-polarity region where the observations are predominantly negative, while the rescaling changes this distribution toward greater agreement with the observed pattern. Along S2 (Figure~\ref{fig:slit_cuts}), the rescaled synthesis reproduces the predominantly negative polarity over much of the latter portion of the slit, in contrast to the baseline, which has the opposite sign. Neither synthesis, however, captures the finer spatial variations or the larger observed field amplitudes.

The improved polarity agreement persists under different pixel selections. For pixels with observed \(\lvert B_\parallel\rvert>3\sigma_B\), the agreement increases from $46.7\%$ in the baseline to $82.3\%$ in the rescaled synthesis (Table~\ref{tab:sign}) where 61.4\% pixels change polarity due to this rescaling with respect to the baseline. Selections based on the observed field amplitude rather than its formal uncertainty show similarly large differences between the syntheses. The improvement also remains when the height range is extended inward to $1.06\,R_\odot$.

These results demonstrate that the inferred longitudinal-field polarity is not determined by the model magnetic field alone. Changes in the plasma state can alter the relative emissivity contributions of oppositely signed magnetic regions along the LOS, potentially reversing the integrated Stokes $V$ signal without changing the underlying field. We examine this mechanism directly in Section~\ref{sec:52}.

\subsection{Line-of-Sight Contributions to Polarized Emission}
\label{sec:52}

\begin{figure*}[htpb]
    \centering
    \includegraphics[width=\linewidth]{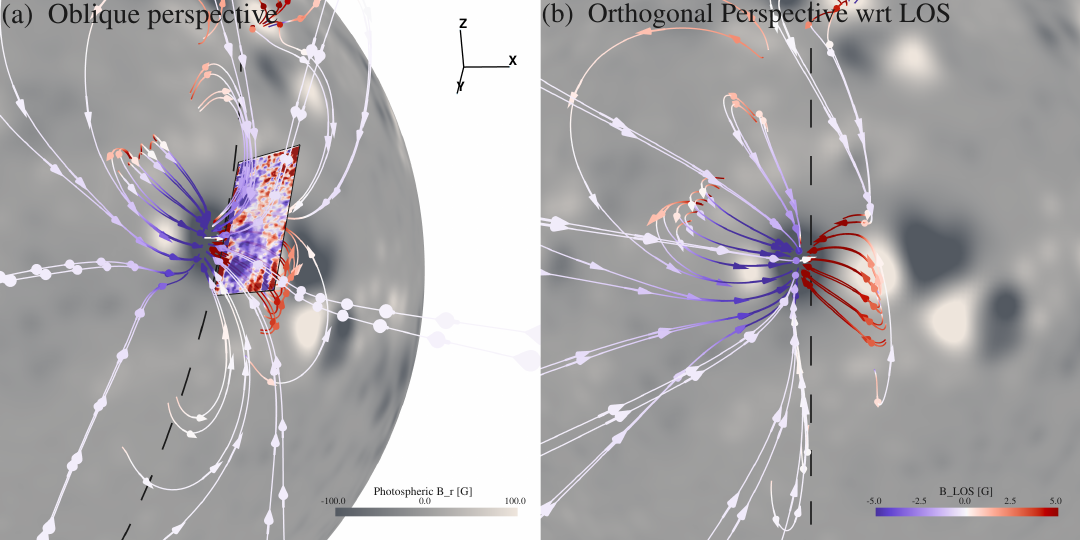}
    \caption{Three-dimensional magnetic connectivity of the MAS solution around the Cryo-NIRSP pointing on 2024 March 23. The same field lines are shown in both panels, colored by the local LOS component $B_{\mathrm{LOS}}$ on a symmetric $\pm5$~G scale (blue negative, red positive), with arrows indicating the field direction. (a) Oblique perspective showing the magnetic connectivity around the Cryo-NIRSP pointing. The solar surface is shaded by the photospheric radial field $B_r$ ($\pm100$~G), the inserted plane displays the observed $B_\parallel$, and the triad at upper right defines the observer frame. (b) Perspective with the LOS lying in the image plane, showing the distribution of $B_{\mathrm{LOS}}$ on either side of the POS (dashed line). The observer is toward the left; regions to the right of the POS are on the far side.}
    \label{fig:fieldlines}
\end{figure*}

We use the forward synthesis to examine how polarized emission is distributed along the LOS and contributes to the integrated signals, which the observations alone cannot resolve. Distance along the LOS is measured from the plane of the sky (Section~\ref{sec:32}), positive away from the observer. We refer to the two halves of each ray as the near and far sides. Figure~\ref{fig:fieldlines} shows field lines traced through the MAS solution around the Cryo-NIRSP field of view, colored by the LOS magnetic-field component. The loops threading the observed FOV exhibit regions of opposite $B_{\mathrm{LOS}}$ on either side of the POS (Figure~\ref{fig:fieldlines}b). Consequently, the inferred longitudinal field depends not only on the magnetic configuration but also on the relative emissivity contributions of these regions to the LOS-integrated Stokes $I$ and $V$ profiles.

\begin{figure*}[htpb]
    \centering
    \includegraphics[width=\linewidth]{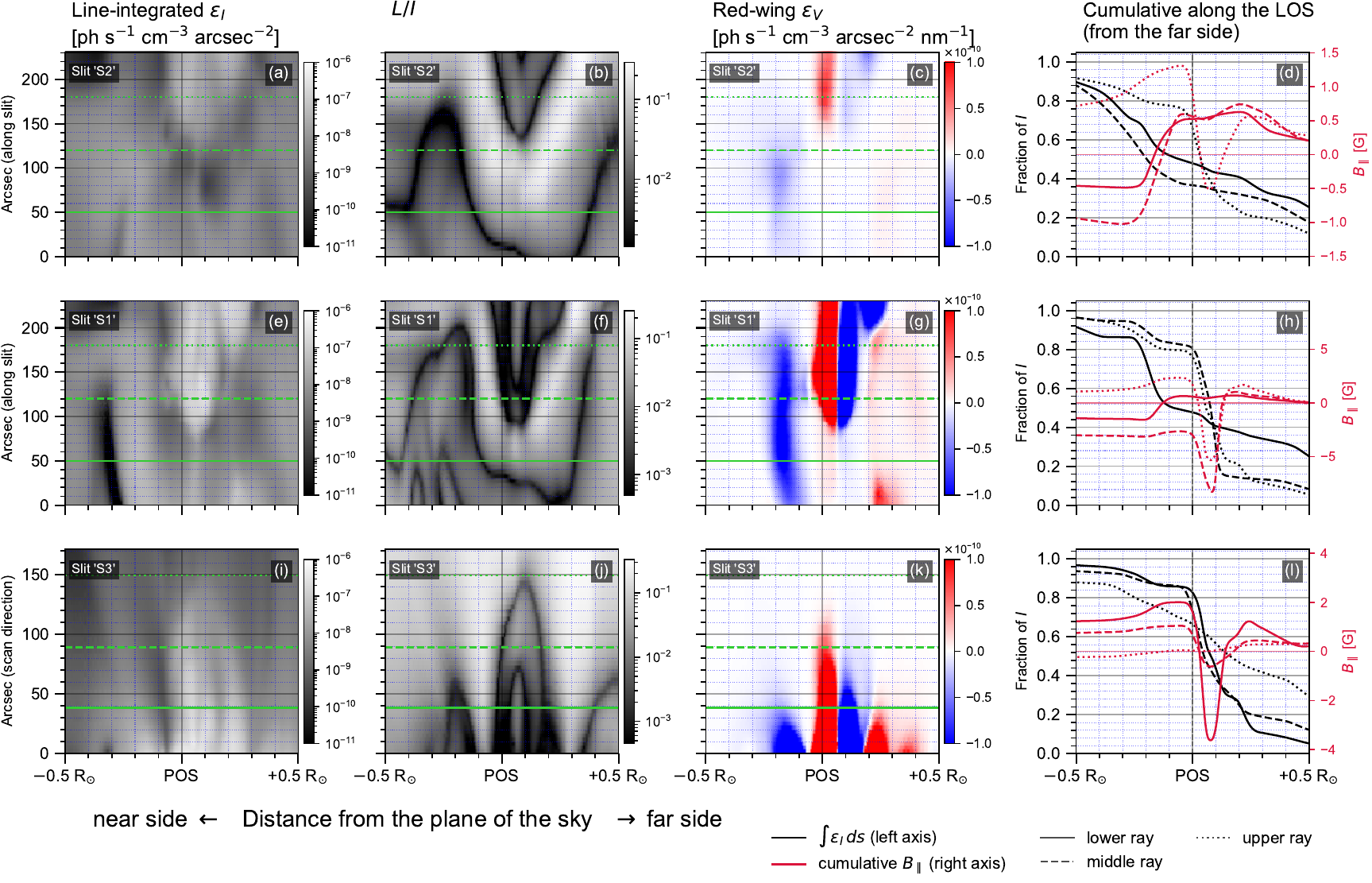}
    \caption{Distribution of polarized emission along the LOS for the baseline synthesis. Rows correspond to tracks S2 (a--d), S1 (e--h), and S3 (i--l) of Figure~\ref{fig:slit_cuts}. The first three columns show the local line-integrated Stokes~$I$ emissivity, linear polarization fraction $(L/I)_{\mathrm{loc}}$, and red-wing Stokes~$V$ emissivity, as defined in the text. The near side is on the left, the far side on the right, and the POS is marked by the vertical dashed line. Green horizontal lines identify three selected rays in each row (solid, dashed, and dotted). The fourth column shows the cumulative wavelength-integrated Stokes~$I$, normalized to its full-LOS value (black, left axis), and the cumulative longitudinal field $B_{\parallel,\mathrm{cum}}$ (red, right axis). These quantities are evaluated by progressively integrating the Stokes spectra from the far boundary toward the observer (right to left); $B_{\parallel,\mathrm{cum}}$ is recomputed at each depth using the WFA estimator rather than obtained by integrating the local magnetic field. Line styles identify the corresponding rays. Because the integrations extend over the full model domain, the plotted cumulative intensity fractions need not span the complete range from zero to unity within the displayed $\pm0.5\,R_{\odot}$ interval.}
    \label{fig:los_baseline}
\end{figure*}

\begin{figure*}[htpb]
    \centering
    \includegraphics[width=\linewidth]{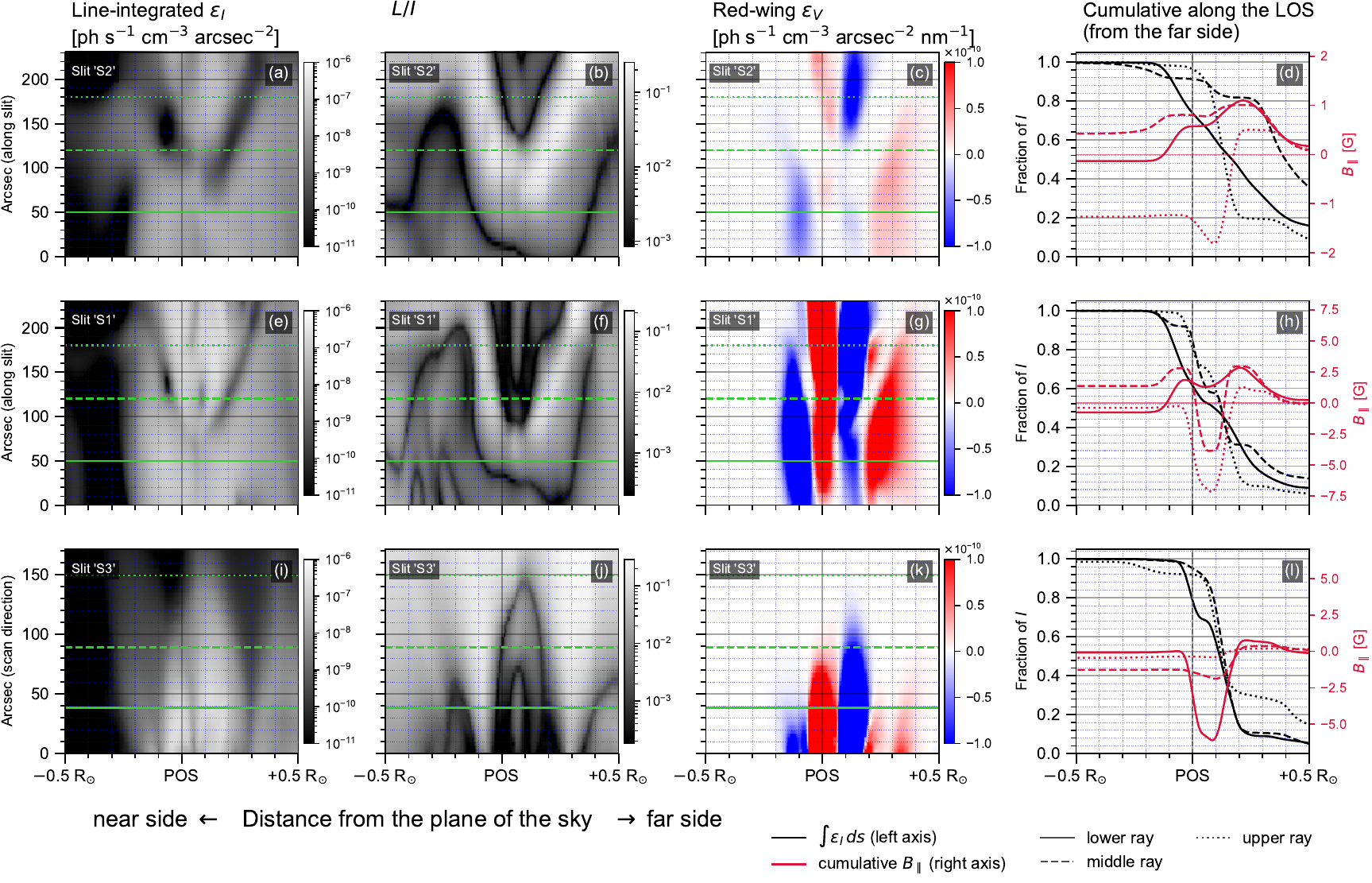}
    \caption{Same as Figure~\ref{fig:los_baseline}, but for the rescaled synthesis ($n_e\rightarrow1.5\,n_e$, $T\rightarrow0.6\,T$). Although the magnetic field is identical to the baseline, the redistribution of polarized emissivity changes the cumulative longitudinal field, including its sign along several rays (fourth column).}
    \label{fig:los_perturbed}
\end{figure*}

Figures~\ref{fig:los_baseline} and \ref{fig:los_perturbed} show the local polarized emissivity distributions along LOS depth for tracks S1--S3 in the baseline and rescaled syntheses, respectively. The first three columns display the line-integrated Stokes $I$ emissivity, the local linear polarization fraction, and the red-wing Stokes $V$ emissivity. We define the local linear polarization fraction as
\begin{equation}
\left(\frac{L}{I}\right)_{\mathrm{loc}}
=
\frac{\sqrt{\bar{\epsilon}_Q^2+\bar{\epsilon}_U^2}}
{\bar{\epsilon}_I},
\end{equation}
where $\bar{\epsilon}_i=\int_{\mathrm{line}}\epsilon_i(\lambda,s)\,\mathrm{d}\lambda$ denotes the wavelength-integrated local emission coefficient. These quantities characterize the polarized emission at each position along the LOS, before spatial integration.

The fourth column of Figures~\ref{fig:los_baseline} and \ref{fig:los_perturbed} instead shows how the signals accumulate along three selected rays per track. We construct these running profiles by progressively integrating the Stokes spectra from the far boundary of the model toward the observer,
\begin{equation}
S_{i,\mathrm{cum}}(\lambda,s)
=
\int_s^{s_{\mathrm{far}}}
\epsilon_i(\lambda,s')\,\mathrm{d}s',
\qquad i\in\{I,V\},
\label{eq:stokes_cumulative}
\end{equation}
where $s_{\mathrm{far}}$ denotes the far boundary of the full model LOS. Because the LOS coordinate increases away from the observer, the upper integration limit is $s_{\mathrm{far}}$, while the lower limit moves toward the observer as the accumulated path length increases. At each depth, we infer the cumulative longitudinal field $B_{\parallel,\mathrm{cum}}$ from the accumulated Stokes $I$ and $V$ spectra using the intensity-weighted WFA estimator of Section~\ref{sec:wfa_mas}. Thus, $B_{\parallel,\mathrm{cum}}$ is not a running integral of the local magnetic field, but an effective field inferred from the accumulated polarized emission. The fourth column shows this cumulative field alongside the accumulated line-integrated intensity, with the latter normalized to its final value over the full LOS.

Consider the upper ray of S2 ($180\arcsec$ along the slit, $1.11\,R_{\odot}$; dotted lines). In the baseline synthesis, $66\%$ of its integrated intensity originates on the far side, with half of the total intensity emitted between $0.18\,R_{\odot}$ behind and $0.04\,R_{\odot}$ in front of the POS (black dotted curve in Figure~\ref{fig:los_baseline}d). Along this ray, the red-wing $\epsilon_V$ changes sign three times, allowing contributions of opposite sign to partially cancel. As the emission accumulates from the far side toward the POS, the cumulative field is only $+0.05$~G at $0.03\,R_{\odot}$ behind the POS. Contributions closer to the POS then raise it to $+0.9$~G at the POS and $+1.3$~G just in front, before additional near-side emission reduces the final inferred field to $+0.6$~G (red dotted curve in Figure~\ref{fig:los_baseline}d).

The rescaled synthesis substantially changes the distribution of polarized emission while leaving the magnetic field unchanged (Figure~\ref{fig:los_perturbed}). The red-wing $\epsilon_V$ likewise exhibits three sign reversals along this ray, but the relative strengths of the contributions change. Reducing the temperature by a factor of $0.6$ shifts much of the \ion{Fe}{13} emission toward plasma that was hotter than the line's formation range in the baseline. Along the same ray, $96\%$ of the integrated intensity now originates on the far side, with half emitted between $0.10$ and $0.18\,R_{\odot}$ behind the POS. The altered weighting of oppositely signed Stokes $V$ contributions changes the cumulative field at the POS from $+0.9$~G to $-1.3$~G. The near-side emission has little further influence, leaving a final inferred $B_\parallel$ of $-1.3$~G, compared with $+0.6$~G in the baseline (Figure~\ref{fig:los_perturbed}d). The rescaled polarity agrees with the observed field at this position ($-7.0$~G, at $11\sigma_B$). The middle ray of S3 shows a similar reversal, from $+0.7$ to $-1.3$~G, against an observed $-4.2$~G.

These examples demonstrate how thermodynamic changes can redistribute the polarized emissivity along an unchanged magnetic configuration, altering the balance of opposite-polarity contributions and reversing the inferred longitudinal-field polarity. This mechanism provides a physical explanation for the improved pixel-by-pixel polarity agreement found in Section~\ref{sec:51}.

\subsection{Thermodynamic Sensitivity, Degeneracies, and Interpretation Limits}
\label{sec:53}

The LOS-dependent changes demonstrated in Section~\ref{sec:52} arise from the sensitivity of \ion{Fe}{13} emissivity to the plasma state, particularly its temperature-dependent contribution function (Figure~\ref{fig:dem}c). Reducing the temperature by a factor of 0.6 shifts the model plasma to lower temperatures relative to this function. Plasma that was too hot to contribute appreciably in the baseline now contributes to the emission, while much of the plasma that emitted in the baseline synthesis moves outside the principal formation-temperature range, where the \ion{Fe}{13} ion fraction is small. The higher density further enhances the emission where \ion{Fe}{13} remains abundant. The distribution of emitting plasma therefore changes rather than the emission being scaled uniformly. This explains why the rescaled intensity is redistributed with height (Section~\ref{sec:51}) and why the relative contributions of different structures along each LOS change (Section~\ref{sec:52}).

The three observables respond differently to this redistribution. The rescaled synthesis produces lower $L/I$, falling below the observed values near the limb and approaching them at greater heights (Figure~\ref{fig:obs_vs_model}b, e, h). This is consistent in part with stronger collisional depolarization at the higher density, although changes in the LOS emissivity weighting may also contribute. The inferred longitudinal-field polarity responds particularly strongly: within $1.09$--$1.14\,R_\odot$, the pixel-by-pixel agreement with the observed polarity rises from $46.7\%$ to $82.3\%$ for pixels above $3\sigma_B$ (Table~\ref{tab:sign}). Because the model magnetic field is identical in both syntheses, including its flux-transport-derived lower boundary (Section~\ref{sec:31}), this change in inferred polarity results from the modified plasma state.

Neither synthesis reproduces the amplitude of the observed $B_\parallel$ (Section~\ref{sec:51}). Cancellation between oppositely signed Stokes $V$ contributions along the LOS reduces the recovered amplitude in the synthesis, and similar cancellation may occur in the observed corona. Its magnitude depends on the distribution and relative weighting of the polarized emissivity along each ray (Section~\ref{sec:52}), which may differ between the model and the actual corona. Differences in the underlying magnetic field, potentially related to uncertainties in the flux-transport-derived lower boundary \citep{Caplan2025ApJS}, may also contribute to the amplitude discrepancy. In addition, selecting pixels by $|B_\parallel|/\sigma_B$ favors larger observed amplitudes \citep[cf.][]{AsensioRamos2009ApJ}. These effects cannot be separated with the present data, leaving the physical origin of the amplitude discrepancy poorly constrained.

The adopted global thermodynamic rescaling is not unique. Density and temperature affect the emission through ionization balance, collisional processes, and atomic level populations, so different combinations can produce similar results for one observable while differing in others (Appendix~\ref{app:sweep}). The uniform rescaling therefore tests the sensitivity of the observables to the plasma state; it is not a self-consistent modification of the MHD solution or a model of coronal heating.

The near- and far-side contributions identified in Section~\ref{sec:52} cannot be separated observationally from a single viewpoint. Observations from additional viewpoints or tomographic inversions that use solar rotation to sample a range of viewing angles \citep{Kramar2006AA,Kramar2016ApJL}, combined with plasma diagnostics such as those of Section~\ref{sec:4}, could constrain how the emitting plasma is distributed along the LOS, improving both the interpretation of the polarimetric signals and the assessment of global MHD models. Temporal evolution introduces a further limitation: the raster was assembled over just over an hour, with approximately $58$~s spent at each position. The resulting map therefore combines measurements acquired at different times, whereas the steady-state synthesis represents a single model configuration. The synthesis also neglects LOS plasma velocities (Section~\ref{sec:32}). Differential Doppler shifts between emitting segments can change how oppositely signed contributions overlap in wavelength and could therefore affect the inferred polarity where these contributions nearly cancel. Including the MHD velocity field in the synthesis would test this effect.

\section{Summary and Conclusions}\label{sec:6}

We have compared off-limb DKIST/Cryo-NIRSP observations of \ion{Fe}{13} from 2024 March 23, including full-Stokes spectropolarimetry at $1074.7\,\text{nm}$ and spectroscopy at $1074.7$ and $1079.8\,\text{nm}$, with polarized emission forward-synthesized from a steady-state global MHD model of the same period. The comparison incorporated independent constraints on the thermal structure from an SDO/AIA differential emission measure inversion and on the electron density from the \ion{Fe}{13} line ratio. A parameter sweep of nineteen synthesis runs, varying the model density and temperature at fixed magnetic field, was used to investigate the sensitivity of the polarized observables to the plasma state.

The model broadly reproduces the POS distribution of the dominant emitting structures, suggesting reasonable agreement in their projected magnetic geometry. However, the modeled emission measure and electron density increasingly fall below the observationally inferred values with height. Thermodynamic rescaling substantially changes the synthesized intensity and linear polarization fraction, bringing aspects of their distributions closer to the observations while introducing discrepancies elsewhere. The inferred longitudinal-field polarity is particularly sensitive to these changes. For pixels with observed $|B_\parallel|>3\sigma_B$ between $1.09$ and $1.14\,R_\odot$, the pixel-by-pixel polarity agreement increases from $46.7\%$ to $82.3\%$, despite the unchanged magnetic field. Neither synthesis, however, reproduces the observed $B_\parallel$ amplitudes. This improved agreement in the polarity of B$_{\parallel}$ does not indicate a more realistic modeled plasma state, since the adopted rescaling increases the departure from the AIA-inferred EM-weighted temperatures. Rather, the rescaling changes which plasma contributes to the \ion{Fe}{13} emission along the LOS, and the resulting change in polarity shows how sensitive the inferred polarity of $B_\parallel$ is to this contribution.

The LOS analysis demonstrates how this change in inferred polarity arises from the redistribution of polarized emissivity among regions with oppositely directed magnetic fields. The resulting Stokes $V$ signal, and hence the apparent longitudinal field inferred through the WFA, depends on the relative contributions of these regions rather than on the magnetic configuration alone. Consequently, even a well-measured longitudinal-field signal does not uniquely constrain the underlying three-dimensional field without information about the emitting plasma. This ambiguity cannot be resolved simply by increasing the polarimetric integration time.

These results emphasize the value of combining observables with complementary sensitivities. The parameter sweep in Appendix~\ref{app:sweep} shows that model states reproducing the observed intensity can differ substantially in $L/I$ and inferred $B_\parallel$ polarity. Requiring consistency among all three, together with independent plasma diagnostics, provides a stronger test of the thermodynamic and magnetic structure than any observable considered alone. This motivates observing strategies that obtain thermal and magnetic information together, particularly through multiple coronal forbidden lines. The \ion{Fe}{13} $1074.7/1079.8\,\text{nm}$ pair already provides a density diagnostic alongside the polarimetry, while lines spanning different formation temperatures could further constrain the LOS emissivity distribution \citep{Dima2016FrASS,Dima2020ApJ}.

Other approaches can provide complementary constraints on the three-dimensional coronal structure. Tomographic inversions using observations over a solar rotation can reconstruct plasma distributions \citep{Kramar2009SoPh,Kramar2014SoPh} and, with polarimetric measurements, aspects of the magnetic field \citep{Kramar2006AA,Kramar2013ApJ,Kramar2016ApJL}. The Coronal Reconstruction Onto B-Aligned Regions (CROBAR) method instead distributes observed EUV emission along field-aligned regions of an extrapolated magnetic field \citep{Plowman2023ApJ,Plowman2026ApJ}, while coronal seismology provides complementary POS magnetic-field estimates when combined with density diagnostics \citep{Yang2020Sci,Yang2024Sci}. These methods have different assumptions and limitations. In particular, the interpretation of spatially unresolved or LOS-integrated signals can depend on the emitting structures, whereas rotational tomography requires sufficient temporal stability during the reconstruction. Combining such approaches with spectropolarimetric forward modeling could help distinguish shortcomings in the modeled plasma distribution from those in the magnetic field.

The implications extend to the validation of global coronal MHD models, including those developed for total solar eclipses. Coronal predictions are routinely forward-modeled for comparison with eclipse observations \citep{Dash2019RNAAS,Dash2020ApJ}, and the 2024 eclipse motivated several independent global models \citep{Downs2025Sci,Liu2026ApJ,Baratashvili2026AA}. Such comparisons have relied heavily on white-light morphology, which constrains the density distribution more directly than the magnetic field. Coronal spectropolarimetry provides an additional test sensitive to the magnetic configuration, although its interpretation requires corresponding constraints on the emitting plasma. Improved photospheric boundary conditions, including far-side magnetic observations and surface-flux-transport approaches \citep{Dash2024ApJ,Solanki2020AA,Caplan2025ApJS}, could further strengthen these comparisons. More generally, tests of the coupled magnetic and thermodynamic state are relevant to global coronal reconstructions used to estimate open magnetic flux and provide boundary conditions for heliospheric and space-weather models \citep{Linker1999JGR,Usmanov2018ApJ,Dash2023MNRAS}.

Several extensions would strengthen this approach. Time-dependent, data-driven MHD simulations would permit comparisons that account for coronal evolution during observations, particularly for rasters assembled over extended periods. Rather than rescaling the thermodynamic state after the MHD calculation, future comparisons could help constrain the coronal heating prescriptions and other model parameters governing density and temperature. The emission measure comparison in Section~\ref{sec:41}, which indicates less plasma above the \ion{Fe}{13} formation range in the model than inferred from EM analysis, offers one such constraint. Additional viewing perspectives would improve constraints on the LOS distribution of emission, while observations of different coronal structures and phases of the solar cycle would test the generality of the behavior found here.

Forbidden-line polarized emission is therefore best understood not as a magnetic measurement contaminated by plasma effects, but as a coupled magnetic and thermodynamic observable. Its interpretation requires constraints on both the magnetic configuration and the distribution of emitting plasma. High-resolution coronal spectropolarimetry from DKIST provides a means to test this coupled structure in global MHD models, extending their validation beyond the morphology of the emitting corona \citep{Rimmele2020SoPh,Fehlmann2023SoPh,Schad2024SciA}.

\begin{acknowledgments}
The research reported herein is based on data collected with the U.S. National Science Foundation (NSF) Daniel K. Inouye Solar Telescope (DKIST), built and operated by the NSF National Solar Observatory (NSO). NSO is managed by the Association of Universities for Research in Astronomy, Inc. (AURA), and funded under a cooperative agreement with the NSF. DKIST is located on land of spiritual and cultural significance to Native Hawaiian people. The use of this important site to further scientific knowledge is done so with appreciation and respect. S.D. thanks the Brinson Foundation for their support through the Brinson Postdoctoral Fellowship at NSO. Data used in this work are courtesy of NASA/SDO and the AIA and HMI science teams. We thank Cooper Downs for helpful discussions and the Predictive Science team for making the global MAS MHD simulation data available.
\end{acknowledgments}

\section*{Data and Code Availability}
The DKIST/Cryo-NIRSP Level-1 data analyzed here are publicly available from the DKIST Data Center under the dataset identifiers listed in Section~\ref{sec:21}. The MAS model outputs, archived at a daily cadence for 2024 March 16 to April 17, are available from \citet{Downs2025Sci_data}. SDO/AIA and SDO/HMI data are available from the Joint Science Operations Center. The forward-synthesis and comparison code and the Cryo-NIRSP spectropolarimetric fitting code are under active development and are available from the authors upon reasonable request.

\begin{contribution}
S.D. performed the spectropolarimetric fitting of Cryo-NIRSP data, forward-modeling and comparative analysis, developed the synthesis and comparison software, and wrote the manuscript. T.A.S. led the Cryo-NIRSP observations and their spectropolarimetric calibration, developed the original line-fitting framework, and edited the manuscript. Both authors contributed to the interpretation of the results.
\end{contribution}

\facilities{DKIST(Cryo-NIRSP), SDO(AIA, HMI)}

\software{aiapy \citep{Barnes2020JOSS},
          Astropy \citep{astropy:2013, astropy:2018, astropy:2022},
          CHIANTI 11.0.2 \citep{Dere1997AAS,Dufresne2024ApJ},
          MAS \citep{Lionello2009ApJ},
          Matplotlib \citep{Hunter2007CSE},
          NumPy \citep{Harris2020Natur},
          pyCELP \citep{pycelp2021ascl},
          SciPy \citep{Virtanen2020NatMe},
          simple\_reg\_dem \citep{Plowman2020ApJ},
          SolarSoft,
          SunPy \citep{SunPy2020ApJ}}

\appendix
\twocolumngrid
\section{Full Thermodynamic Parameter Sweep}\label{app:sweep}

\begin{figure*}[htpb]
    \centering
    \includegraphics[width=\linewidth]{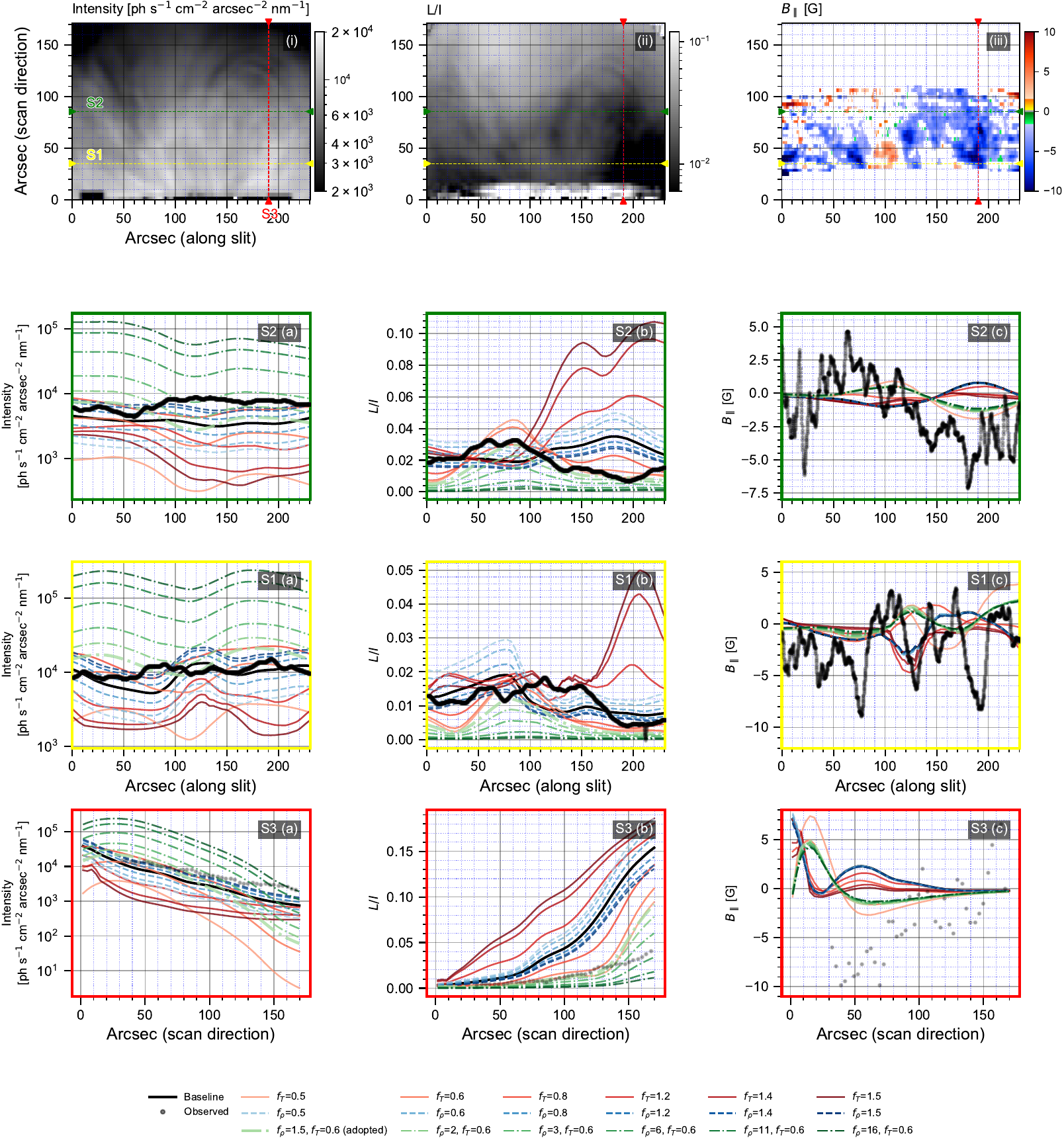}
    \caption{Full thermodynamic sweep underlying the rescaling adopted in Section~\ref{sec:34}. Top row: observed (i) intensity, (ii) $L/I$ and (iii) $B_{\parallel}$ maps with the tracks S1--S3, as in Figure~\ref{fig:slit_cuts}. Lower rows: profiles along S2, S1 and S3 of (a) intensity, (b) $L/I$ and (c) $B_{\parallel}$. The observations are shown as black points and the baseline as a thick black line. Temperature-only runs ($f_{\rho}=1$, $f_{T}=0.5$--$1.5$) are solid red lines, density-only runs ($f_{T}=1$, $f_{\rho}=0.5$--$1.5$) dashed blue lines, and density runs at $f_{T}=0.6$ ($f_{\rho}=1.5$--$16$) dash-dotted green lines, with darker colors for larger factors; the adopted run ($f_{\rho}=1.5$, $f_{T}=0.6$) is drawn thicker. The magnetic field is identical in every run.}
    \label{fig:sweep}
\end{figure*}

Figure~\ref{fig:sweep} shows all 19 synthesis runs defined in Section~\ref{sec:34} along tracks S1--S3, together with the Cryo-NIRSP observations. Of the three observables, intensity varies substantially across the thermodynamic parameter sweep but is also the least discriminating: taken alone, it can be brought into approximate agreement with the observations for a broad range of $(f_{\rho},f_T)$. The linear polarization fraction provides a stronger constraint, while the inferred $B_{\parallel}$ polarity is particularly sensitive to temperature rescaling and responds only modestly to density variations alone. Lowering the temperature can also bring $L/I$ closer to the observations, but sufficiently large reductions diminish the \ion{Fe}{13} intensity as increasing portions of the plasma fall below the line's principal formation-temperature range. Increasing the density can compensate for this reduction, but sufficiently large density enhancements produce excessive emission and, through stronger collisional depolarization, suppress $L/I$ below the observed values.

For all the 19 synthesis runs, we also calculate the fractional change in polarity reversal with respect to the baseline case and their respective agreement with observed B$_{\parallel}$ in Table~\ref{tab:flips}. Density rescaling alone changes the sign of fewer than 1\% of the pixels. In contrast, a temperature rescaling modifies the polarity of inferred magnetic field substantially. The polarity response is therefore primarily controlled by the temperature rescaling.

\begin{table}[htbp]
\centering
\caption{Polarity variation in synthetic $B_\parallel$  for all cases relative to the baseline synthesis}
\label{tab:flips}
\footnotesize
\begin{tabular*}{\columnwidth}{@{\extracolsep{\fill}}lrr@{}}
\hline\hline
$(f_\rho,\ f_T)$ & Sign changed & Agreement \\
\hline
$(1,\ 1)$ baseline & \nodata & 46.7\% \\[6pt]
\multicolumn{3}{@{}l@{}}{\textit{Density only}} \\[2pt]
$(0.5,\ 1)$   & 0.2\%  & 46.9\% \\
$(0.6,\ 1)$   & 0.1\%  & 46.8\% \\
$(0.8,\ 1)$   & 0.1\%  & 46.8\% \\
$(1.2,\ 1)$   & 0.4\%  & 46.6\% \\
$(1.4,\ 1)$   & 0.5\%  & 46.5\% \\
$(1.5,\ 1)$   & 0.6\%  & 46.4\% \\[6pt]
\multicolumn{3}{@{}l@{}}{\textit{Temperature only}} \\[2pt]
$(1,\ 0.5)$   & 63.6\% & 79.8\% \\
$(1,\ 0.6)$   & 61.4\% & 82.3\% \\
$(1,\ 0.8)$   & 28.8\% & 69.1\% \\
$(1,\ 1.2)$   & 3.3\%  & 49.8\% \\
$(1,\ 1.4)$   & 30.8\% & 71.1\% \\
$(1,\ 1.5)$   & 37.8\% & 78.2\% \\[6pt]
\multicolumn{3}{@{}l@{}}{\textit{Density and temperature}} \\[2pt]
$(1.5,\ 0.6)$ & 61.4\% & 82.3\% \\
$(2,\ 0.6)$   & 61.7\% & 81.9\% \\
$(3,\ 0.6)$   & 62.0\% & 81.7\% \\
$(6,\ 0.6)$   & 62.6\% & 81.1\% \\
$(11,\ 0.6)$  & 62.7\% & 81.0\% \\
$(16,\ 0.6)$  & 63.0\% & 80.6\% \\
\hline
\end{tabular*}
\par\vspace{6pt}
\noindent\parbox{\columnwidth}{%
    \raggedright\footnotesize
    \textit{Note.} Percentages are based on a fixed set of 852 pixels across all runs selected based on  $\vert{}B_\parallel\vert{}>3\sigma_B$ between $1.09$ and $1.14\,R_\odot$ (Table~\ref{tab:sign}). The ``Sign changed" column indicates deviations from the baseline synthetic polarity, while ``Agreement" represents the fraction of pixels matching the observed polarity. The magnetic field is identical in every run. We also note that density rescaling marginally affects the polarity agreement and for the case ($f_{\rho}$ = 1, $f_{T}$ = 0.6) the agreement is identical to our selected case presented in Table~\ref{tab:sign}.}
\end{table}

\bibliography{citations}{}
\bibliographystyle{aasjournalv7.1}

\end{document}